\documentclass[a4paper,11pt]{article}
\usepackage[margin=25mm]{geometry}

\usepackage{amsmath,amssymb,amsfonts}
\usepackage{bm}
\usepackage{braket}

\usepackage{authblk}
\usepackage{array}

\usepackage[style=numeric, sorting=none,citestyle=numeric-comp]{biblatex}
\usepackage{xcolor}
\usepackage{hyperref}

\definecolor{linkcolour}{rgb}{0,0.0,1} 
\hypersetup{colorlinks,breaklinks,urlcolor=linkcolour,linkcolor=linkcolour, citecolor=linkcolour}

\usepackage{doi}
\usepackage{graphicx}
\usepackage{multirow}
\usepackage{caption}
\usepackage{subcaption}

\usepackage{tikz}
\usepackage[compat=1.1.0]{tikz-feynman}
\usetikzlibrary{positioning}
\usepackage[compat=1.1.0]{tikz-feynhand}

\newcommand{\dst}{D^*}
\newcommand{\ds}{D_s}
\newcommand{\dsst}{D_s^*}
\newcommand{\dsz}{D_{s0}^*}
\newcommand{\dszero}{D_{s0}^{*}(2317)^{+}}
\newcommand{\dso}{D_{s1}}
\newcommand{\dsone}{D_{s1}(2460)^{+}}
\newcommand{\tcc}{T_{cc}^+}
\newcommand{\tccen}{T_{cc}(3875)^{+}}
\newcommand{\ddk}{\dst D K}

\newcommand{\pidsdst}{\pi \ds \dst }
\newcommand{\pidsstd}{\pi \dsst D }

\newcommand{\gtddst}{g_{\tcc,D\dst}}
\newcommand{\gdszd}{g_{\dsz,KD}}
\newcommand{\gdsod}{g_{\dso,K\dst}}
\newcommand{\mev}{{\rm MeV}}
\newcommand{\gev}{{\rm GeV}}

\newcommand{\im}{\operatorname{Im}}

\newcommand{\dd}{\text{d}}

\makeatletter
\newcommand{\vast}[1]{\bBigg@{#1}}
\makeatother

\graphicspath{{images/}{figs/}}

\title{A study of the $\ddk$ system}

\author[1]{Anuvind Asokan\thanks{a.asokan@fz-juelich.de}}
\author[2,3,4]{Feng-Kun Guo\thanks{fkguo@itp.ac.cn}}
\author[5]{Christoph Hanhart\thanks{c.hanhart@fz-juelich.de}}

\affil[1]{\it \small Institute for Advanced Simulation 4,
Forschungszentrum Jülich, D-52425 Jülich, Germany}
\affil[2]{\it \small Institute of Theoretical Physics, Chinese Academy of Sciences, Beijing 100190, China}
\affil[3]{\it \small School of Physical Sciences, University of Chinese Academy of Sciences, Beijing 100049, China}
\affil[4]{\it \small South China Center for Particle and Nuclear Physics, Southern Center for Nuclear-Science Theory (SCNT), Institute of Modern Physics, 
Chinese Academy of Sciences, Huizhou 516000, China}
\affil[5]{\it \small Institute for Advanced Simulation 4 and Cluster of Excellence ``Color meets Flavor'',
Forschungszentrum Jülich, D-52425 Jülich, Germany}

\begin{document}
\maketitle

\begin{abstract}
We investigate the three-body system $D^*DK$, whose two-body subsystems all contain bound states of molecular type. One therefore expects the three-body system to bind as well, in analogy to what happens for light nuclei. 
Including the inelastic channels $\pi D_s D^*$ and $\pi D_s^* D$, we always find two poles of the scattering amplitudes in the absence of a three-body contact term for momentum cutoffs between 1.00 and 1.75~GeV, contrary to most earlier studies, which found only one state. 
The pole positions depend sensitively on the cutoff, and this dependence is largely absorbed by a three-body contact term. Once this term is fixed to reproduce a given binding energy, the corresponding width shows a much weaker cutoff dependence and is at most about 11~MeV if the poles are bound states with masses below the $D_{s0}^*(2317)D^*$ threshold. We also show that the pole positions can be reliably extracted from the line shapes of the inelastic channels using Pad\'e approximants.
\end{abstract}

\newpage

\section{Introduction}
\label{sec:intro}

In the heavy quark sector many states were discovered since 2003 that show properties at odds
with variants of the
conventional quark model that do not consider hadronic loop effects. Prominent
examples in systems of open heavy flavor are in the singly heavy sector the
$D^*_{s0}(2317)^+$~\cite{BaBar:2003oey}
and the
$D_{s1}(2460)^+$~\cite{CLEO:2003ggt},
and in the doubly heavy sector the $T_{cc}(3875)^+$~\cite{LHCb:2021vvq}.
These are accompanied by a plethora
of states in the hidden flavor sector.
There are still various hypotheses discussed for the nature of those states; for recent reviews see
Refs.~\cite{Ali:2017jda,Guo:2017jvc,Olsen:2017bmm,Albuquerque:2018jkn,Liu:2019zoy,Guo:2019twa,Brambilla:2019esw,Chen:2022asf,Liu:2024uxn,Chen:2024eaq,Wang:2025sic,Dai:2026fkg,Bai:2026atm}.
One of the most widely discussed
options to explain the structure of multi-quark states is the  hadronic molecule hypothesis, where
it is assumed that their structure is by far dominated by a combination of
the most simple color-singlet hadrons
interacting via some residual strong force in analogy to the nuclear interactions.
Different criteria were put forward to identify those molecular states in observables. For various aspects of hadronic molecules, we refer to Ref.~\cite{Guo:2017jvc}.

Many works predicted the emergence of three-body bound states based on certain two-body input for various systems~\cite{Canham:2009zq,Hagen:2010wh,SanchezSanchez:2017xtl,Debastiani:2017vhv,Ma:2017ery,Ren:2018pcd,MartinezTorres:2018zbl,Tan:2024omp,Ren:2024mjh,Pan:2025xvq,Jia:2026qah}; in particular, in Refs.~\cite{Ma:2017ery,Tan:2024omp,Ren:2024mjh,Zhang:2024yfj,Pan:2025xvq,Jia:2026qah} the same system is studied as in this work.
The search for these
states in current day experiments is still ongoing. Due to the complex nature of three-body interactions
and a lack of experimental data to fix the free parameters of the interactions,
only ranges for the binding energies of these states can be extracted from the literature.
An important property that
aids
in the experimental search for these states is their decay width.
An estimate of the widths is also very valuable to judge how cleanly one expects
those states to be distinguishable from the background. 

In this work, we study the $\ddk$ three-body system using an approach
based on chiral dynamics to
investigate the decay widths of the
emerging exotic bound states in the system.\footnote{In this work, quasi-bound states, which become unstable because of the existence of inelastic channels which are not essential for the formation of the states, are referred to as ``bound states'' for simplicity.}
The approach is based on the formulation discussed in Ref.~\cite{Zhang:2021hcl}, which is extended to include contributions from inelastic channels and three-body force terms.
These extensions allow us to extract decay widths as a function of the yet unknown binding energies.
We locate the three-body states directly as poles of the amplitude in the complex energy plane and independently extract them from the line shapes of the two final states with Pad\'e approximants. In this way we also provide a method that allows for a reliable extraction of the pole locations of the bound states directly from the data.

Contrary to most works that have investigated the $\ddk$ system so far~\cite{Ma:2017ery,Tan:2024omp,Ren:2024mjh,Zhang:2024yfj,Pan:2025xvq}, we find two poles of the scattering amplitudes, and in most of the parameter space both are bound states below the $\dsz D^*$ threshold, instead of just one.
The presence of two poles is qualitatively consistent with the findings of Ref.~\cite{Jia:2026qah} using the fixed-center approximation. 
However, contrary to the last reference, which does not include a three-body contact term and performs the calculation with a fixed cutoff, we claim that without additional input one cannot fix the masses of the three-body bound states: Only the binding energy differences  between the states and their widths can be predicted, once one of the two states is discovered experimentally. In addition, the widths we find are significantly larger than those of Ref.~\cite{Jia:2026qah}. 

The paper is organized as follows. Section~\ref{sec:formalism} introduces the coupled-channel dimer--spectator formalism, with the inclusion of inelastic channels and the three-body force. 
In Sec.~\ref{sec:line shape_construction}, we construct the line shape functions of the inelastic channels $\pidsdst$ and $\pidsstd$, which are used to extract the pole positions with Pad\'e approximants. The results of the poles and line shape analyses using the Pad\'e approach are presented in Sec.~\ref{sec:results}. 
Section~\ref{sec:summary} summarizes our findings. Technical details are relegated to the appendices.

\section{Formalism}
\label{sec:formalism}

\begin{figure}[tbp]
\centering
\includegraphics[width=\linewidth]{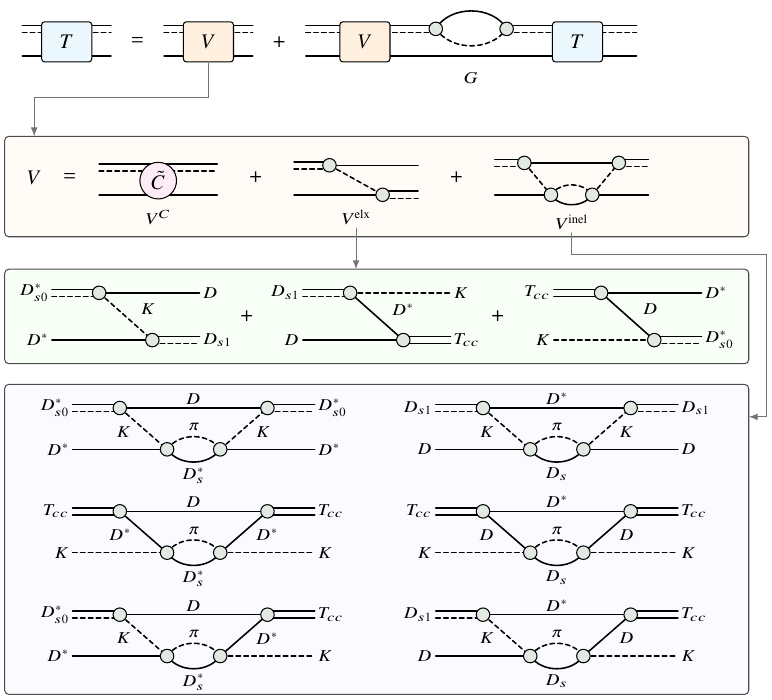}
\caption{Structure of the coupled-channel dimer--spectator equation. From top to
bottom: the LS equation; the decomposition of the kernel into the
three-body contact term $V^C$, the one-particle exchanges $V^{\rm elx}$ and the inelastic loops $V^{\rm inel}$; the
exchange diagrams between the three channels; and the inelastic
loops. Here $T$, $V$ and $G$ denote the dimer--spectator scattering amplitude, the interaction
kernel and the dressed dimer--spectator propagator, respectively. Double, single and dashed
lines denote dimers, heavy mesons and the exchanged or emitted light mesons.}
\label{fig:kernel_overview}
\end{figure}

In the approach of Ref.~\cite{Zhang:2021hcl} the three-body system is treated as an effective dimer--spectator two-body
system. 
The dimers are auxiliary effective fields in the two-body subsystems, which are hadronic-molecular candidates in our case.
The two-body interactions within the subsystems are then parametrized by the residues at the pertinent poles of the amplitudes describing the states as hadronic molecules.
The dimer--spectator scattering is then cast into a Lippmann-Schwinger (LS)
equation formalism with relativistic kinematics.
In particular, a channel $i\rightarrow j$ transition amplitude is given by
\begin{align}
    T_{ij}(E,p,p') = V_{ij}(E,p,p') + \sum_l\int_{0}^{\Lambda} \frac{4\pi q^2 \dd q}{(2\pi)^3}V_{il}(E,p,{q})G_{l}(E,{q})T_{lj}(E,{q},p'),
    \label{eq:Tmatlipp}
\end{align}
where $\Lambda$ is the hard cutoff momentum scale to regularize the integral,
$i,j,l$ are the dimer-spectator channel indices, $E$ is the total energy of the 
dimer--spectator system in the total center-of-mass (c.m.) frame, $p$ and $p'$
the incoming and outgoing momenta, $V_{ij}(E,p,p')$ the potential and $G_{l}(E,q)$ the propagator
of the dimer--spectator pair. We study the system with all pairs interacting in $S$ waves;
therefore, the potential $V_{ij}$ in Eq.~\eqref{eq:Tmatlipp} is $S$-wave projected and can thus be written as
\begin{align}
    V_{ij}(E,p,p') = \frac{1}{2} \int_{-1}^{+1} \dd\cos{\theta}\, V_{ij}(E,p,p',\cos{\theta}),
    \label{eq:swaveproj}
\end{align}
where $\theta$ is the angle between the incoming and outgoing momenta.

The potentials we employ are derived using time-ordered perturbation theory (TOPT). With the truncation of the potentials adopted here, the solutions for the $T$-matrix violate covariance at any finite order in the potential. 
An alternative formulation maintaining manifest Lorentz covariance is given in Ref.~\cite{Mai:2017vot}. Notice, however, that manifest covariance alone does not guarantee the correct analytic structure of the amplitudes, as exemplified by the appearance of unphysical singularities in the $B$-matrix formalism~\cite{Dawid:2020uhn}.
For a dispersive formulation of three-body scattering, see Ref.~\cite{Zhang:2026eez}. 
The quantitative effect of the covariance violation is studied in Ref.~\cite{Zhang:2021hcl} for the $KK\Bar{K}$ system.
The study demonstrates that the violation of covariance is small and, if need be, it can be restored in a systematic way.
Moreover, the diagrams needed for that restoration, the so-called stretched boxes, appear formally at the same order as additional diagrams, the crossed boxes, that are not generated by the covariant scattering equations.
We therefore use the formalism of Ref.~\cite{Zhang:2021hcl}
to study the $D^*DK$ system,
extending it to include inelastic channels and three-body forces.

\subsection{Coupled-channel potential elements}
\label{subsec:coup_channel}

We study the $\ddk$ system in the isospin $I = 1/2$ and strangeness $S = 1$ configuration.
The hadronic molecules in the two-body subsystems, called dimers in what follows, are $\dszero$ in the $DK$,
$\dsone$ in the $D^*K$ and $\tccen$ in the $DD^*$ channel.
All three states appear as bound states, which are poles on the physical sheet of the complex plane of the corresponding two-body energy.
Thus, the effective dimer--spectator channels read in increasing order of their thresholds, see
Table~\ref{tab:thresholds_couplings},
$\dsz\dst$, $\dso D$ and $\tcc K$.
Compared to the diagrams for the elastic three-body interactions, depicted in the third line
of Fig.~\ref{fig:kernel_overview}, the diagrams with the other time ordering
are suppressed by a factor of the typical binding energies studied ($E_b \le 100$~MeV)
over the mass of the dimers. Moreover, those topologies do not introduce significant $E_b$ dependencies.
Therefore, these kinds of diagrams can be absorbed into the
effective three-body force and do not need to be
included explicitly.

\begin{table}[tb]
    \centering
    \caption{Thresholds relevant for the analysis in absolute values and as distances from the
    lowest-lying elastic threshold (thr$_0$). A positive (negative) value for the relative distance implies the threshold lies below (above) the $\dsz D^*$ threshold. The last two columns show the pole couplings used for the
    elastic channels. For completeness we also show the inelastic channels above the elastic ones, although
    they are not included in our study. The thresholds and differences between thresholds are in units of MeV, while the coupling values are in units of GeV.} 
    \begin{tabular}{cccccc}
    \hline
    & Particles & Threshold (thr) & thr$_0-$thr & Couplings & Coupling values\\
    \hline
        \multirow{3}{2cm}{Elastic channels}  &$\dsz \dst$ & $4326.4$ & $\phantom{-}0$ & $\gdszd$ & $\phantom{-}9.4$ \\
                                            & $\dso D$ & $4326.8$ & $-0.4$ & $\gdsod$ & $\phantom{-}10.1$ \\
                                            & $\tcc K$ & $4370.5$ & $-44.1$ & $\gtddst$ & $-5.6$ \\
        \hline
        \multirow{5}{2cm}{Inelastic channels} & $\pi \ds \dst$ & $4114.9$ & $\phantom{-}211.5$&&\\
                                            & $\pi \dsst D$ & $4117.5$ & $\phantom{-}208.9$&&\\
                                            & $\pi D \dst K$ & $4509.5$ & $-183.1$&&\\
                                            & $\eta \ds \dst$ & $4524.8$ & $-198.4$&&\\
                                            & $\eta \dsst D$ & $4527.3$ & $-200.9$&&\\
    \hline
    \end{tabular}
    \label{tab:thresholds_couplings}
\end{table}

We label the channels by the spectator particles. 
Channel $i=1,2$ or 3 consists of the spectator $i$ and the dimer $d_i$, and
the constituents of $d_i$ are denoted by $i_1$ and $i_2$,
\begin{align}
    &i=1: &1&=\dst,  & d_1\ (1_11_2) &=\dsz\ (DK), \nonumber\\
    &i=2: & 2&=D, &  d_2\ (2_12_2)&=\dso\ (\dst K), \nonumber\\
    &i=3: & 3&=K, &  d_3\ (3_13_2)&=\tcc\ (D\dst). \nonumber
\end{align}
Each dimer in a channel is formed by the two particles that are not the spectator in that channel, so
the constituents of $d_i$ are the spectators in the other two channels.
Which of them is denoted $i_1$ and which $i_2$ is fixed by the momentum
routing of the corresponding diagram (as labeled in Figs.~\ref{fig:t-chforward}, \ref{fig:self} and~\ref{fig:inel-ch1} below).
Masses and energies carry the same labels, e.g.\
$\omega_i(p)=\sqrt{m_i^2+p^2}$ and $\omega_{d_i}(p)=\sqrt{m_{d_i}^2+p^2}$.
In the transition $i\rightarrow j$ ($i\neq j$), the dimer $d_i$ breaks up into the outgoing
spectator $j$ and its other constituent, which is exchanged and forms the dimer $d_j$ together with
the incoming spectator $i$, see Fig.~\ref{fig:t-chforward}. The exchanged particle is thus the
constituent shared by $d_i$ and $d_j$, which we denote by $i_1=j_1$.
The elastic scattering potential in the c.m. frame for channel $i\rightarrow j$ is then given by
\begin{align}
    V^{\mathrm{elx}}_{ij}(E,p,p',\cos{\theta}) = g_{i} g_{j} N_{ij}\,\mathrm{iso}_{ij}\, \frac{1}{2\omega_{i_1}({q})} \frac{1}{\left[E - \omega_j(p') - \omega_i(p) - \omega_{i_1}({q}) \right]},
    \label{eq:elastic_pot}
\end{align}
with
\begin{align}
    \omega_{i_1} ({q}) = \sqrt{m_{i_1}^2 + p{}^2 + p'{}^2 - 2\,p\,p' \cos{\theta} } \,\,.
\end{align}
Here $\omega_i$ and $\omega_j$ are the energies of the incoming and outgoing spectators,
$\omega_{i_1}$ the energy of the exchanged particle with momentum $\vec{q} = \vec p-\vec{p}\,'$,
$\mathrm{iso}_{ij}$ stands for the isospin factors provided in Table~\ref{tab:isospinfacs} and $N_{ij}$ is
the normalization factor from TOPT:
\begin{align}
    N_{ij} = \frac{1}{\sqrt{16\,\omega_i(p)\,\omega_{d_i}(p)\,\omega_j(p')\,
    \omega_{d_j}(p')}}.
    \label{eq:Nnorm}
\end{align}

\begin{figure}[tb]
    \centering
    \includegraphics{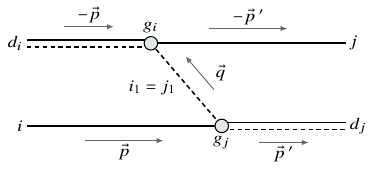}
    \caption{One-particle exchange contribution $V^{\mathrm{elx}}_{ij}$ to the potential,
    Eq.~\eqref{eq:elastic_pot}. The dimer $d_i$ breaks up into the outgoing spectator $j$ and the
    exchanged constituent $i_1=j_1$, which forms the dimer $d_j$ with the incoming spectator $i$.
    Lines are drawn as in the decomposition of the kernel in Fig.~\ref{fig:kernel_overview}:
    solid lines denote heavy and dashed lines light mesons, and a dimer is drawn as the pair of
    lines of its two constituents. The exchanges for the individual channels are shown in
    Fig.~\ref{fig:kernel_overview}.}
    \label{fig:t-chforward}
\end{figure}

The couplings $g_{i/j}$ are extracted from the residues of the dimers.
For details on the calculation of pole couplings from residues we refer to the review of
resonances in Ref.~\cite{ParticleDataGroup:2026mpi}. We use the
pole couplings extracted in Refs.~\cite{Fu:2021wde,Du:2021zzh} in our analysis.
The values of the couplings used are shown in Table~\ref{tab:thresholds_couplings}
in the isospin basis.\footnote{
    The $\tcc$ coupling
    quoted from Ref.~\cite{Du:2021zzh} was calculated in a non-relativistic framework. The
    coupling was given with respect to the energy squared following Eq.~\eqref{eq:residueEsq}, where
    $E$ is the energy and $T_{ij}(E)$ the on-shell scattering amplitude.
    Hence, the derived coupling was dimensionless:
    \begin{align}
        g_ig_j = \lim_{E\to E_{\mathrm{pole}}}(E^2-E^2_{\mathrm{pole}}){T}_{ij}(E)
        = 2 E_{\mathrm{pole}} \lim_{E\to E_{\mathrm{pole}}}(E-E_{\mathrm{pole}}){T}_{ij}(E) ,
         \label{eq:residueEsq}
    \end{align}
    with
    $
        E_{\mathrm{pole}} \approx M_D + M_{D^*}.
    $
    To make the  dimensions of the $\tcc$ coupling consistent with our analysis, we need to take into account the different field normalizations:
    \begin{align}
        \gtddst^{\text{Ref.~\cite{Du:2021zzh}}}(2E_{\mathrm{pole}})^{{-1}/{2}} \sqrt{2M_D 2M_{D^*}2E_{\mathrm{pole}}} = \gtddst^{\rm ours} .
        \label{eq:gdim}
    \end{align}
} 
The spectator isospin state fixes the isospin state exchanged from the dimer. Therefore, the products of the couplings listed in Table~\ref{tab:thresholds_couplings} need to be multiplied by the isospin factors provided in Table~\ref{tab:isospinfacs}.
The isospin decompositions and our phase convention are given in Appendix~\ref{apsec:iso_decomp_phase}.
Some contributions to the potential are shown explicitly in Fig.~\ref{fig:kernel_overview}.

\begin{table}[tb]
    \centering
    \caption{Isospin factors in the respective channels. Here the indices $1,2,3$
    stand for the channels $\dsz \dst, \dso D, \tcc K,$ respectively, labeled by their
    spectators $\dst$, $D$ and $K$, and the subscript
    ``inel'' for contributions via the inelastic channels.}
    \label{tab:isospinfacs}
    \begin{tabular}{lc}
    \hline
      Channels   &  Isospin factor\\
    \hline
       $\mathrm{iso}_{11} = \mathrm{iso}_{22} = \mathrm{iso}_{33}$ (contact term only) & $\phantom{-}1$ \\
       $\mathrm{iso}_{12} = \mathrm{iso}_{13}$  & $\phantom{-}1/2$ \\
       $\mathrm{iso}_{23}$ & $-1/2$ \\
       $\mathrm{iso}_\text{11,inel} = \mathrm{iso}_\text{22,inel} = \mathrm{iso}_\text{33,inel}$  & $\phantom{-}3/4$ \\
       $\mathrm{iso}_\text{13,inel}$ & $\phantom{-}3/4$ \\
       $\mathrm{iso}_\text{23,inel}$  & $-3/4$ \\
       \hline
    \end{tabular}
\end{table}

\subsection{Dimer--spectator propagator}
\label{subsec:dimer_spec_prop}

The dimer--spectator propagator in channel $i$ is based on
\begin{align}
G_{0i}(E,q)=\left[E-\omega_i(q)-\sqrt{m_{0,i}^2+q^{\,2}}-g_{0i}^2\Pi_i(E,q)\right]^{-1},
\end{align}
where $m_{0,i}$ and $g_{0i}$ are the bare dimer mass and the bare coupling, respectively.
For every spectator momentum $\vec q$ (with its modulus denoted by $q$), the renormalized propagator $G_i(E,q)$ has a pole at the
energy $E_{\mathrm{p}}(q)=\omega_i(q)+\omega_{d_i}(q)$
with unit residue (see Appendix~\ref{apsec:renorm_prop}), which results in
\begin{align}
    G_i(E,q) = \Big[(E - E_{\mathrm{p}}) - g_i^2\,\Pi_{R,i}(E,q)\Big]^{-1},
    \label{eq:propself}
\end{align}
with the twice-subtracted self-energy
\begin{align}
    g_i^2\Pi_{R,i}(E,q) = g_i^2\Big[\Pi_i(E,q)-\Pi_i(E_{\mathrm{p}},q)
    -(E-E_{\mathrm{p}})\,\partial_E\Pi_i(E,q)\big|_{E=E_{\mathrm{p}}}\Big],
    \label{eq:PiRdef}
\end{align}
where $E_{\mathrm{p}}\equiv E_{\mathrm{p}}( q)$ throughout.
Here $\omega_i$ and
$\omega_{d_i}$ are the energies of the spectator and of the dimer, respectively, and $g_i$ is the
physical coupling of the dimer to its constituents, as determined from the residue of the two-body amplitude at the dimer pole (Table~\ref{tab:thresholds_couplings}).
Equivalently we may write
\begin{equation}
    G_i(E,q) = \Big[Z_i(q)\,(E - E_{\mathrm{p}})
    - g_i^2\big(\Pi_i(E,q)-\Pi_i(E_{\mathrm{p}},q)\big)\Big]^{-1},
    \label{eq:G_fixedp}
\end{equation}
with
\begin{equation}
        Z_i(q) = 1 + g_i^2\,\partial_E\Pi_i(E,q)\big|_{E=E_{\mathrm{p}}},
    \label{eq:Zfactor}
\end{equation}
The renormalization factor depends on the spectator momentum because, in the time-ordered formalism with a three-momentum cutoff, the self-energy of a moving dimer
depends on $E$ and on $\vec q$ separately. In solving the scattering equation, Eq.~(\ref{eq:Tmatlipp}), both subtraction terms are evaluated at real $\vec q$ and at the energy $E_{\mathrm{p}}(q)$, which
lies below the constituent threshold of the bound dimer. They are therefore
real, independent of $E$, and require no analytic continuation of the self-energy.

The conditions imposed above, a pole of the renormalized propagator at $E_{\mathrm{p}}(q)$ with unit residue,
fix the inverse dimer--spectator propagator only up to terms of order $\left(E-E_{\mathrm{p}}\right)^2$.
An equally justified subtraction scheme is given by the one used in Ref.~\cite{Zhang:2021hcl}, where
the self-energy is subtracted along the on-shell curve,
\begin{align}
    G_i^{\mathrm{on}}(E,q) = \Big[ Z_i^{\perp} (q)\, (E - E_\mathrm{p}(q))
    - g_i^2\big(\Pi_i(E,q)- \Pi_i(E,q_{\mathrm{on}}(E))\big)\Big]^{-1},
    \label{eq:G_on}
\end{align}
where $q_{\mathrm{on}}(E)$ is the on-shell momentum for the energy $E$, given by
\begin{align}
    q_{\mathrm{on}}(E) = \frac{\sqrt{E^2 - (m_{d_i} +m_i)^2}\sqrt{E^2 - (m_{d_i} -m_i)^2}}{2E}.
    \label{eq:qcm}
\end{align}
Imposing the condition that the renormalized propagator has unit residue at $E=E_{\mathrm{p}}$,
we obtain\footnote{Using $Z_i^{\perp}(q)$ instead of $Z_i(q)$, which was used in Ref.~\cite{Zhang:2021hcl}, in Eq.~\eqref{eq:G_on} is necessary to ensure unit residue at the pole in the on-shell scheme. }
\begin{align}
    Z_i^{\perp}(q) &= 1 + g_i^2\left[\partial_E\Pi_i(E,q)
                                            - \frac{\dd}{\dd E}\,\Pi_i\left(E,q_{\mathrm{on}}(E)\right)\right]_{E=E_{\mathrm{p}}} \nonumber\\
                    &= 1 + g_i^2\left[\partial_E\Pi_i(E,q)
                                            - \partial_E\Pi_i(E,q) -\partial_q\Pi_i(E,q) \frac{\dd q_{\mathrm{on}}}{\dd E} \right]_{E=E_{\mathrm{p}}} \nonumber\\
                                       &= 1 - g_i^2\,\frac{\partial_q\Pi_i(E,q)\big|_{E=E_{\mathrm{p}}}}
                                       {\dd E_{\mathrm{p}}/\dd q},
    \label{eq:Zperp}
\end{align}
where we used $\dd q_{\mathrm{on}}/\dd E=(\dd E_{\mathrm{p}}/\dd q)^{-1}$, with $\dd E_{\mathrm{p}}/\dd q = q\,[\omega_i^{-1}(q)+\omega_{d_i}^{-1}(q)]$.
The inverse propagators corresponding to Eqs.~\eqref{eq:propself} and \eqref{eq:G_on} agree
at $E = E_{\mathrm{p}}(q)$ and differ only at order $\left(E-E_{\mathrm{p}}\right)^2$.
We treat this difference as a systematic uncertainty of the scheme. For $E < m_i + m_{d_i}$ the
on-shell momentum is imaginary and $\Pi_i(E,q_{\mathrm{on}}(E))$ is obtained by analytic continuation
of the loop integral in its external momentum. Unless stated otherwise, all results are obtained with Eq.~\eqref{eq:G_fixedp}, which we will call the fixed-momentum scheme;
the on-shell scheme enters only in the line shape analysis of Sec.~\ref{subsec:pade_results}, where the difference
between the two schemes is studied and shown to be tiny.

\begin{figure}[tb]
\centering
   \includegraphics{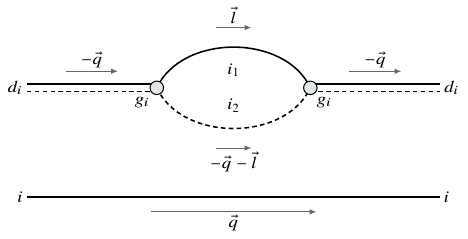}
     \caption{Contribution of the dimer self-energy to the propagator.
     The double lines represent the dimer $d_i$, the single solid line the spectator $i$, and the dashed lines the loop of the constituents $i_1$ and $i_2$ of the dimer.}
     \label{fig:self}
\end{figure}

The self-energy term captures the effect of the two-meson loop in the
dimer propagator in the presence of the spectator, as shown in
Fig.~\ref{fig:self}.
The self-energy $\Pi_i$ of the dimer $d_i$, which carries the index of its channel because
the masses of the constituents and of the dimer differ from channel to channel, corresponds
to the diagram shown in Fig.~\ref{fig:self} and is given by
\begin{align}
    g_{0i}^2\Pi_i(E,q) = \frac{g_{0i}^2}{2\omega_{d_i}(q)} \int \frac{\dd^3 l}{(2\pi)^3}
        \frac{1}{4\,\omega_{i_1}(l)\,\omega_{i_2}(-q-l)} \frac{1}{E - \omega_{i_1}(l) - \omega_{i_2}(-q-l) - \omega_{i}(q)},
        \label{eq:unre_self_en}
\end{align}
where the factor $1/(2\omega_{d_i})$ is the normalization of the dressed dimer
leg~\cite{Hanhart:2010wh,Zhang:2021hcl}, and the spectator enters only through its
energy in the denominator in the second line. Details of the self-energy integration are given
in Appendix~\ref{apsec:renorm_prop}.

\subsection{Inclusion of inelastic channels}
\label{subsec:inel_channel}

We here extend the formalism to include the contributions from inelastic channels
that allow us to calculate
 the decay widths of
the three-body bound states. The inelastic thresholds potentially relevant
for the analysis of the $\ddk$ system are listed in Table~\ref{tab:thresholds_couplings}.
Of those we include the contributions from $\pi \ds \dst$ and $\pi \dsst D$ channels explicitly, which are the only three-body channels with thresholds lying below the lowest dimer--spectator threshold of the system.
The other three-body channels are sufficiently high in energy so that their effects can be absorbed into 
the three-body contact term introduced in Sec.~\ref{subsec:3bodyforce}.

\begin{figure}[tb]
    \centering
         \includegraphics{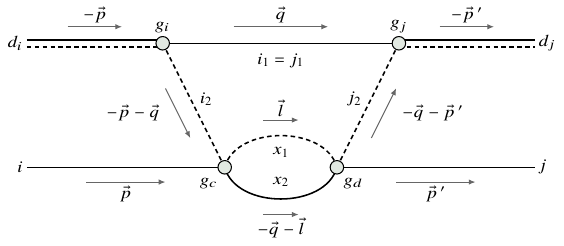}
         \caption{Illustration of the contribution from the inelastic channels.
         The double lines represent the dimers $d_i$ and $d_j$, the dashed lines the
         constituents $i_2$ and $j_2$. The loop contains the particles $x_1x_2=\pi D_s^{(*)}$
         of the inelastic channel.}
         \label{fig:inel-ch1}
\end{figure}
We take into account the contributions from the inelastic channels via diagrams of the type illustrated in Fig.~\ref{fig:inel-ch1}.  The contribution of the diagrams is given by
\begin{align}
    V_{ij}^\mathrm{inel}(E,p,p',\cos\theta) ={}& g_{i}g_{j} N_{ij}\,\mathrm{iso}_{ij,\mathrm{inel}}\, \int\frac{\dd^3q}{(2\pi)^3}   \nonumber\\
    &\times\frac{1}{2\omega_{i_2}(-p-q)}\frac{1}{\left[E - \omega_{i_1}(q)-\omega_{i_2}(-p-q) - \omega_i(p) \right]} \,\,\,\,\Sigma(E,q )\nonumber\\
    &\times\frac{1}{2\omega_{j_2}(-q-p')}\frac{1}{{\left[E - \omega_{i_1}(q)-\omega_{j_2}(-q-p') - \omega_{j}(p') \right]}},
    \label{eq:v_inel}
\end{align}
where $\Sigma(E,q)$ is the inner loop given by
\begin{align}
    \Sigma(E,q) = \int \frac{\dd^3l}{(2\pi)^3} \frac{g_c\,g_d}{8\omega_{i_1}(q)\omega_{x_1}(l)\omega_{x_2}(-q-l)} \frac{1}{\left[E - \omega_{i_1}(q)-\omega_{x_1}(l) - \omega_{x_2}(-q-l) \right]}.
    \label{eq:inner_loop_int}
\end{align}
Here $g_{i/j}$ are the couplings of the dimer to its constituents listed in Table~\ref{tab:thresholds_couplings}.
In the notation of Fig.~\ref{fig:inel-ch1}, the dimer $d_i$ splits into its constituents $i_1$ and $i_2$.
The constituent $i_1=j_1$ is shared by $d_i$ and $d_j$, and propagates between the two dimer vertices,
while $i_2$ scatters with the spectator $i$ into the pair $x_1x_2=\pi D_s^{(*)}$ in the loop, which in turn scatters into the spectator $j$ and the second constituent $j_2$ of $d_j$.
The intermediate particles $i_1$, $x_1$ and $x_2$ thus form the inelastic channel under consideration,
i.e., $\pi \ds \dst$ or $\pi \dsst D$. For $i=j=3$ either constituent of the $\tcc$ can play the role
of $i_1$, and both diagrams are included, see Fig.~\ref{fig:kernel_overview}.
The $g_c$ and $g_d$ vertices are taken to be the Weinberg-Tomozawa term from the leading-order (LO)\,$D \phi$ interaction
of the heavy-light chiral Lagrangian~\cite{Burdman:1992gh,Wise:1992hn,Yan:1992gz}.
This is justified since the inner loops, described by $\Sigma(E,q)$, propagate a $D_s^{(*)}$ meson and a pion and are thus of
isospin 1, which shows much weaker interactions than the isoscalar subsystems that form the molecular states~\cite{Guo:2009ct}.
This is supported by a recent study of the $D_{s1}(2460)^+\to D_s^+\pi^+\pi^-$~\cite{Fu:2026txr}, where it is shown explicitly that resumming the isospin-1 $D K$--$D_s\pi$ amplitude at next-to-leading order in unitarized chiral perturbation theory leads to only a marginal difference in the line shapes compared with the ones without resummation.

\begin{figure}[tb]
    \centering
    \includegraphics{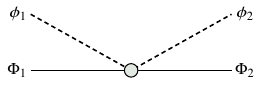}
    \caption{LO \,$D \phi$ interaction term. The solid (dashed) line represents the heavy (light) meson involved.}
    \label{fig:WT-term}
\end{figure}

The $g_c$ or $g_d$ vertex from the LO heavy-light interaction using the particle labeling of Fig.~\ref{fig:WT-term} is as follows:
\begin{align}
    g_{c/d} = C_{\mathrm{LO}}\frac{p_{\Phi1} \cdot p_{\phi1} + p_{\Phi1} \cdot p_{\phi2} + p_{\Phi2} \cdot p_{\phi1} + p_{\Phi2} \cdot p_{\phi2}}{4 F^2_{\pi}}
    \label{eq:LOcoupling}
\end{align}
where $C_{\mathrm{LO}}$ is a fixed numerical factor from the Lagrangian dependent on the particles involved (see Refs.~\cite{Guo:2009ct, Liu:2012zya}),
$F_{\pi} = 92.21~\mev$ is the pion decay constant, and
$p_{\Phi i}$'s ($p_{\phi i}$'s) are the four-momenta of the heavy (light) particles.
The factor $C_{\mathrm{LO}} = 1$ for the $D^{(*)}K \rightarrow D_s^{(*)}\pi$
transition. Details about the explicit evaluation of the
integral in Eq.~\eqref{eq:v_inel}
are provided  in Appendix~\ref{apsec:inelint}.
All the inelastic diagrams contributing in the different coupled channels are shown in Fig.~\ref{fig:kernel_overview} explicitly.

\subsection{Inclusion of three-body force}
\label{subsec:3bodyforce}

The elastic interactions provided so far lead to
results that depend on the cutoff employed~\cite{Bedaque:1998kg, Bedaque:1998km}. 
This dependence is unphysical and can be absorbed into a three-body contact term that needs to be fixed by external input. Thus, the formalism is not predictive for the mass or binding energy of a single emerging bound state. 
But once the contact term is fixed from one binding energy, the locations of more bound states (if they exist) can be predicted, and we can also provide estimates of the widths from inelastic channels for any given binding energy.

\begin{figure}[tb]
    \centering
    \begin{subfigure}[b]{0.33\textwidth}
        \centering
        \includegraphics{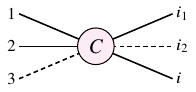}
        \caption{}
        \label{subfig:contact}
    \end{subfigure}\hfill
    \begin{subfigure}[b]{0.33\textwidth}
        \centering
        \includegraphics{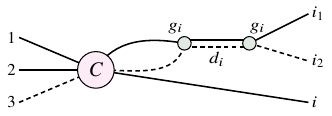}
        \caption{}
        \label{subfig:contactdimspec}
    \end{subfigure}\hfill 
    \begin{subfigure}[b]{0.33\textwidth}
        \centering
        \includegraphics{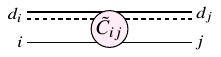}
        \caption{}
        \label{subfig:Ctilde}
    \end{subfigure}
     \caption{Contributions of the three-body force: (a) the three-meson contact $C$;
     (b) the contact followed by the loop that forms the dimer, Eq.~\eqref{eq:contact_def_deriv};
     (c) the dimer--spectator contact $\tilde{C}_{ij}(p,p')$ of Eq.~\eqref{eq:Ceffdef}.
     The incoming mesons $1$, $2$, $3$ are the $\dst$, $D$ and $K$; on the outgoing side
     $i$ is the spectator, and $i_1$, $i_2$ are the constituents of the dimer $d_i$ of channel $i$.}
     \label{fig:contact}
\end{figure}

Our starting assumption is that a single coupling constant, $C$,
captures the $\ddk\rightarrow\ddk$ contact interaction, Fig.~\ref{fig:contact}~(a).
With the state normalization of Eqs.~\eqref{eq:Tmatlipp}, \eqref{eq:elastic_pot} and~\eqref{eq:Nnorm},
a factor $(2\omega_a)^{-1/2}$
needs to be included for each of the six external mesons, such that $C$ has dimension~$[\text{mass}]^{-2}$.
The contact term enters the dimer--spectator picture via a loop as
shown in Fig.~\ref{fig:contact}~(b).
Diagrams (a) and (b) always appear together and need to be summed.
For the incoming mesons $1$, $2$, $3$ and, on the outgoing side, the spectator $i$ and the
constituents $i_1$ and $i_2$ of the dimer $d_i$, this
can be expressed as
\begin{align}
    & \frac{1}{\sqrt{8\,\omega^{\mathrm{in}}_1\,\omega^{\mathrm{in}}_2\,\omega^{\mathrm{in}}_3}}
      \left[ \frac{C}{\sqrt{8\,\omega_i\,\omega_{i_1}\omega_{i_2}}}  + \frac{C}{\sqrt{2\omega_i}}\,\sqrt{2\omega_{d_i}}\,\Pi_i\left(E,q\right)\,g_i\,G_i\left(E,q\right)
      \frac{1}{\sqrt{2\omega_{d_i}}}\,\frac{g_i}{\sqrt{4\,\omega_{i_1}\omega_{i_2}}} \right] \nonumber \\
    ={}& \mathcal{N}^{\mathrm{in}}\,\mathcal{N}^{\mathrm{out}}
       \Big[ C + C \Pi_i\left(E,q\right)g_iG_i\left(E,q\right)g_i \Big] \nonumber \\
    ={}& \mathcal{N}^{\mathrm{in}}\,\mathcal{N}^{\mathrm{out}}\, C
       \left[{G_i}^{-1}\left(E,q\right) +  \Pi_i\left(E,q\right){g_i}^2\right] G_i\left(E,q\right) \nonumber \\
    ={}& \mathcal{N}^{\mathrm{in}}\,\mathcal{N}^{\mathrm{out}}\, C
       \left[ \frac{E - E_{\mathrm{p}}}{g^2_i}  +  \Pi_i\left(E_{\mathrm{p}},q\right) + (E-E_{\mathrm{p}})\,\partial_E\Pi_i(E,q)\big|_{E=E_{\mathrm{p}}} \right] G_i\left(E,q\right) g^2_i .
    \label{eq:contact_def_deriv}
\end{align}
Here, $\mathcal{N}^{\mathrm{in}} = (8\,\omega^{\mathrm{in}}_1\omega^{\mathrm{in}}_2\omega^{\mathrm{in}}_3)^{-1/2}$
and $\mathcal{N}^{\mathrm{out}} = (8\,\omega_i\,\omega_{i_1}\omega_{i_2})^{-1/2}$ are the vertex factors of the
incoming and the outgoing mesons, see diagrams (a) and (b) in Fig.~\ref{fig:contact}, and in every channel both sets of mesons are the $\dst$, $D$ and $K$. 
In the second term, the constituents $i_1$ and $i_2$ form a loop between the contact and the dimer vertex, which
together with the factor $1/\sqrt{2\omega_{d_i}}$ of that vertex gives
$\sqrt{2\omega_{d_i}}\,\Pi_i$, cf.\ Eq.~\eqref{eq:unre_self_en}; the second factor
$1/\sqrt{2\omega_{d_i}}$ belongs to the vertex where the dimer decays. Both terms thus
carry the same vertex factors $\mathcal{N}^{\mathrm{in}}\mathcal{N}^{\mathrm{out}}$.
To arrive at the last line we used 
Eq.~(\ref{eq:propself})
and the relation between the renormalized and the unrenormalized loop function, Eq.~(\ref{eq:PiRdef}).
The first and the third term in the last line of Eq.~\eqref{eq:contact_def_deriv} are proportional to $E-E_{\mathrm{p}}$ and thus are of the order of the infrared scale. 
The second term, $\Pi_i(E_{\mathrm{p}},q)$, is the
subtraction constant of the propagator in Eq.~\eqref{eq:PiRdef},
and is $\sim 1/(2\omega_{d_i})$. We may therefore write
\begin{equation}
    \mathcal{N}^{\mathrm{in}}\mathcal{N}^{\mathrm{out}}
    \Big[C + C \Pi_i\left(E,q\right)g_iG_i\left(E,q\right)g_i\Big] \sim
    \mathcal{N}^{\mathrm{in}}\mathcal{N}^{\mathrm{out}}\left[C\frac{g_i}{2\omega_{d_i}}\right]G_i\left(E,q\right) g_i \ .
\end{equation}
Of the factors $\mathcal{N}^{\mathrm{out}}/(2\omega_{d_i})$ on the right-hand side,
$1/\sqrt{2\omega_{d_i}}$ and $(4\,\omega_{i_1}\omega_{i_2})^{-1/2}$ belong, together with
the second $g_i$, to the decay of the outgoing dimer, and
$(4\,\omega_i\,\omega_{d_i})^{-1/2}$ is the normalization of the outgoing dimer--spectator pair.
Applying the same argument to the incoming state, we obtain the normalization factor $N_{ij}$ of Eq.~\eqref{eq:Nnorm} for the dimer--spectator contact-term interaction shown in Fig.~\ref{fig:contact}~(c).
Thus, we define the three-body contact term in the dimer--spectator formalism as
\begin{align}
    \Tilde{C}_{ij} = \mathrm{iso}_{ij}N_{ij}g_iCg_j.
    \label{eq:Ceffdef}
\end{align}
The normalization factorizes, $N_{ij}(p,p') = n_i(p)\,n_j(p')$ with
\begin{align}
    n_i(p) = \frac{1}{\sqrt{4\,\omega_i(p)\,\omega_{d_i}(p)}} ,
    \label{eq:nleg}
\end{align}
so the contact term remains separable,
$\tilde{C}_{ij}(p,p') = n_i(p)\,c_{ij}\,n_j(p')$ with the dimensionless matrix
$c_{ij} = \mathrm{iso}_{ij}\,g_i\,C\,g_j$.

\begin{figure}[tb]
    \centering
    \includegraphics{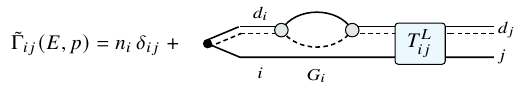}
    \caption{Sketch of the vertex function $\tilde{\Gamma}_{ij}(E, p)$ given in
    Eq.~\eqref{eq:Gammaij}. The dot denotes the contact vertex with the factor $n_i$ of
    Eq.~\eqref{eq:nleg}.}
    \label{fig:Gammaij}
\end{figure}
With this, the full three-body scattering can be expressed using the two-potential formalism~\cite{Gell-Mann:1953dcn} as
\begin{align}
    T_{ij}(E,p,p') = T^L_{ij}(E,p,p') + T^S_{ij}(E,p,p'),
    \label{eq:t_full}
\end{align}
where $T^L_{ij}$ represents the long-range contributions to the full $T$-matrix, i.e., scattering without the three-body contact term.
The part with short-range contributions represented by $T^S_{ij}$ is given by
\begin{align}
    T^S_{ij}(E,p,p') = \sum_{k,m,n} \tilde{\Gamma}^{\mathsf{T}}_{ik}(E, p) \tilde{D}_{km}(E)\,c_{mn}\, \tilde{\Gamma}_{nj}(E, p'),
    \label{eq:t_short}
\end{align}
where
\begin{align}
    \tilde{\Gamma}_{ij}(E, p) &=  n_i(p)\,\delta_{ij} + \int \frac{\dd^3k}{(2\pi)^3}\, n_i(k)\,G_{i}(E,k)\, T_{ij}^L(E,k,p)
    \label{eq:Gammaij}
\end{align}
describes the vertex function of the short-range dimer--spectator
interaction, dressed by the long-range interaction described by $T^L$, see Fig.~\ref{fig:Gammaij}. 
Analogously, the propagation of the dimer--spectator system in the presence of contact interactions now reads
\begin{align}
    \tilde{D}_{ij}(E) &= \left[ \delta_{ij} - \sum_k c_{ik}\, \Delta_{kj}(E) \right]^{-1},
    \label{eq:dtilde}
\end{align}
with
\begin{align}
    \Delta_{kj}(E) &= \int \frac{\dd^3p}{(2\pi)^3}\,\tilde{\Gamma}_{kj}(E, p)\, G_{j}(E,p)\, n_j(p).
    \label{eq:Pi_prop}
\end{align}

Note that the decomposition of Eq.~(\ref{eq:t_full}) is done
for technical reasons only: In this form all quantities that
contain $T^L$ can be pre-evaluated. The only free
parameter of the formalism, $C$, defined in Eq.~(\ref{eq:Ceffdef}), then enters
not in an integral equation, but
in the algebraic equation (\ref{eq:t_short}); see also Ref.~\cite{Zhang:2026iyr} for an analogous treatment.

\section{Construction of line shape function}
\label{sec:line shape_construction}

As stated earlier, the strength of the three-body contact interaction $C$ for a given cutoff,
which is the only free parameter in the theory, needs to be determined from one physical input, which can be chosen as the binding energy of a bound state of the three-particle system. 
However, for a given binding energy and cutoff, we can make predictions for the width of the three-body bound state. The pole positions are determined directly in the complex energy plane in Sec.~\ref{sec:results}.
In addition, we construct a line shape function representing what would be seen in experiment if the three-body bound states had the given binding energy.
The line shapes are then fitted with Pad\'e approximants to provide an alternative extraction of the pole parameters that uses the amplitude on the real energy axis.
This procedure, which is tested in our present work, may also be used to 
extract pole locations from experimental data, once they become available.

\begin{figure}[tb]
    \centering
    \includegraphics{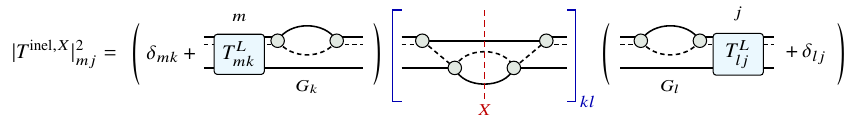}
    \caption{Diagrammatic form of $|T^{\mathrm{inel},X}|^2_{mj}$ given in Eq.~\eqref{eq:tinelX}. The blue
    brackets enclose the inelastic loop $V^{\mathrm{inel},X}_{kl}$, whose absorptive part enters,
    and the red dashed line marks the cut through its intermediate state $X$. The factors in
    parentheses on either side contain the rescattering through the long-range interaction, and the
    terms $\delta_{mk}$ and $\delta_{lj}$ describe the transition without it.}
    \label{fig:tinelX}
\end{figure}

From the discussion in the previous section it follows that the production rate
from a point source into a given inelastic channel $X$,  i.e., $\pidsdst$ or $\pidsstd$, can be written as
\begin{align}
    \sigma^X\!(E) ={}& \sum_{m,k,j,l} \int \frac{\dd^3p_{\alpha}}{(2\pi)^3}\int \frac{\dd^3p_{\beta}}{(2\pi)^3}\,
       g_m\, \tilde{D}_{mk}^\dagger(E)\, n_k(p_{\alpha})\, G_k^*(E,p_{\alpha})\,
       |T^{\mathrm{inel},X}|^2_{kj}(E,p_{\alpha},p_{\beta}) \nonumber \\
       &\times G_j(E,p_{\beta})\, n_j(p_{\beta})\, \tilde{D}_{jl}(E)\,g_l \ .
       \label{eq:dcayrate}
\end{align}
Here we assume equal short-distance production strengths for the three elastic channels, apart from the dimer couplings and the normalization factors.
The couplings $g_{m/l}$ and the normalization factors $n_k(p_\alpha)$ and $n_j(p_\beta)$ appear here for the same reason as they appear in the three-body contact term, see Sec.~\ref{subsec:3bodyforce}.
The $T$-matrix that provides the transition to the inelastic channels driven by the long-range interaction reads
\begin{align}
   |T^{\mathrm{inel},X}|_{mj}^2(E,p_{\alpha},p_{\beta}) ={}& \sum_{kl} \int \frac{\dd^3p_{\gamma}}{(2\pi)^3} \int \frac{\dd^3p_{\delta}}{(2\pi)^3}\left[\delta_{\alpha\gamma}\delta_{mk} +  T_{mk}^{L\,*}(E,p_{\alpha},p_{\gamma}) G_k^*(E,p_{\gamma}) \right] \nonumber \\
    & \times \left(-2\,\mathrm{Im}\left[V_{kl}^{\mathrm{inel},X}(E,p_{\gamma},p_{\delta})\right]\right)  \left[G_l(E,p_{\delta})T_{lj}^{L}(E,p_{\delta},p_{\beta}) + \delta_{lj}\delta_{\delta\beta}\right],
    \label{eq:tinelX}
\end{align}
where the momentum indices are represented by Greek letters and the channel indices by Latin letters as before, and $\delta_{\alpha\gamma}\equiv (2 \pi)^3 \delta^{(3)}\left(\vec{p}_\alpha-\vec{p}_\gamma\right)$ ensures momentum conservation.
The factor $-2\,\mathrm{Im}\,V^{\mathrm{inel},X}$ follows from putting the intermediate particles in channel $X$ on shell and can be evaluated using the Sokhotski-Plemelj formula. 
A graphical representation of Eq.~\eqref{eq:tinelX} is
shown in Fig.~\ref{fig:tinelX}.
Notice that the three-body phase space of the final state $X$ in Eq.~\eqref{eq:dcayrate} is already included in the imaginary part of the inelastic potential.

\section{Results}
\label{sec:results}

In this section, we give results for the poles of the scattering amplitudes and the line shapes.
Poles are searched for on the unphysical Riemann sheets of the complex energy plane reached by analytic continuation across the inelastic $\pidsdst$ and $\pidsstd$ cuts.
In addition, the three dimer--spectator channels leads to more Riemann sheets.
We label the Riemann sheets by the signs of the imaginary parts of the c.m. momenta of the two-body channels $\dsz D^*$, $\dso D$ and $T_{cc}K$, in this order, such that the bound states poles are located on the $(+++)$ Riemann sheets.
Notice that we will always look at the sheets with the inelastic channels on their unphysical sheets unless otherwise stated explicitly (see footnote~\ref{fn:sheets} below). 

The poles are obtained as zeros of $\det(1-VG)$, with the full potential $V$ introduced in Eq.~\eqref{eq:Tmatlipp} and Fig.~\ref{fig:kernel_overview},
and the dressed propagator $G_{ij}=\delta_{ij}G_i$, with $G_i$ provided in Eq.~\eqref{eq:propself}. With the pole position 
\begin{align}
    \sqrt{s_R} = M_R - i \frac{\Gamma}{2},
    \label{eq:pole_para}
\end{align}
we define the binding energy with respect to the $\dsz D^*$ threshold,
\begin{align}
    E_b = E_{\mathrm{thr}} - M_R ,
    \label{eq:bind_en_def}
\end{align}
so that a bound state has $E_b>0$. 

The calculations were performed with several cutoff values, and for each of them the contact-term $C$ was varied 
from positive (repulsive) to negative (attractive) values, the latter leading to stronger binding. 
We do not expect the physical three-body bound state to be bound too deeply. Previous studies of the $\ddk$ system~\cite{Ma:2017ery,Tan:2024omp,Ren:2024mjh,Zhang:2024yfj,Pan:2025xvq} reported
the deepest bound state at $39~\mev$ below the $\dsz D^*$ threshold~\cite{Zhang:2024yfj}.\footnote{Note that the binding energies reported in these studies are with respect to the $\ddk$ threshold. Binding energies we quote here are with respect to the $\dsz D^*$ threshold and are thus reduced by about 45~MeV, the binding energy of the $\dsz$ with respect to the $DK$ threshold, compared to those provided in the works quoted above.}

\subsection{Poles of the amplitudes}
\label{subsec:twostates}

We find that for every cutoff value considered here the amplitude has two poles in the energy window studied at least for some ranges of the strength of the three-body force. This qualitatively confirms the findings of Ref.~\cite{Jia:2026qah}; however, quantitatively our results deviate somewhat as will be discussed below. 
We denote the two poles as A and B. 

Table~\ref{tab:C0_poles} lists the pole positions with the three-body contact term $C$ switched off. The strong cutoff dependence of the pole positions calls for the inclusion of a three-body force to absorb this dependence.
Pole A is a quasi-bound state for all cutoff values considered, as is pole B for $\Lambda= 1.50$ and $1.75~\gev$.
For $\Lambda=1.00~\gev$, pole B is a broad resonance on the $({-}{-}{+})$ sheet above both the $\dsz D^*$ and $\dso D$ thresholds, and a quasi-bound state B is obtained when the contact term $C$ is introduced with $C\lesssim-0.62~\gev^{-2}$.

\begin{table}[tb]
    \centering
    \caption{Poles of the three-body amplitude with the three-body contact term set to zero and the corresponding Riemann sheets.
    The signs refer to those of the imaginary parts of the c.m. momenta of the $\dsz\dst$, $\dso D$ and $\tcc K$ channels, respectively, with $+$ ($-$) denoting the physical (unphysical) sheet. 
    For comparison, the $\dsz D^*$ and $\dso D$ thresholds are at $4326.4$ and $4326.8~\mev$, respectively.
    All poles listed here are on the unphysical sheets of both the
    $\pidsdst$ and $\pidsstd$ channels.}
    \label{tab:C0_poles}
    \begin{tabular}{c|cc|cc}
    \hline
    $\Lambda$ [GeV] & Pole A [MeV] & Sheet & Pole B [MeV] & Sheet \\
    \hline
    $1.00$ & $4324.3-1.1i$ & $({+}{+}{+})$
       & $4335.9-27.4i$ & $({-}{-}{+})$ \\
    $1.50$ & $4305.5-2.5i$ & $({+}{+}{+})$
       & $4298.0-4.4i$ & $({+}{+}{+})$ \\
    $1.75$ & $4279.6-2.3i$ & $({+}{+}{+})$
       & $4233.0-1.9i$ & $({+}{+}{+})$ \\
    \hline
    \end{tabular}
\end{table}

\begin{figure}[htbp]
    \centering
    \includegraphics[width=0.495\linewidth]{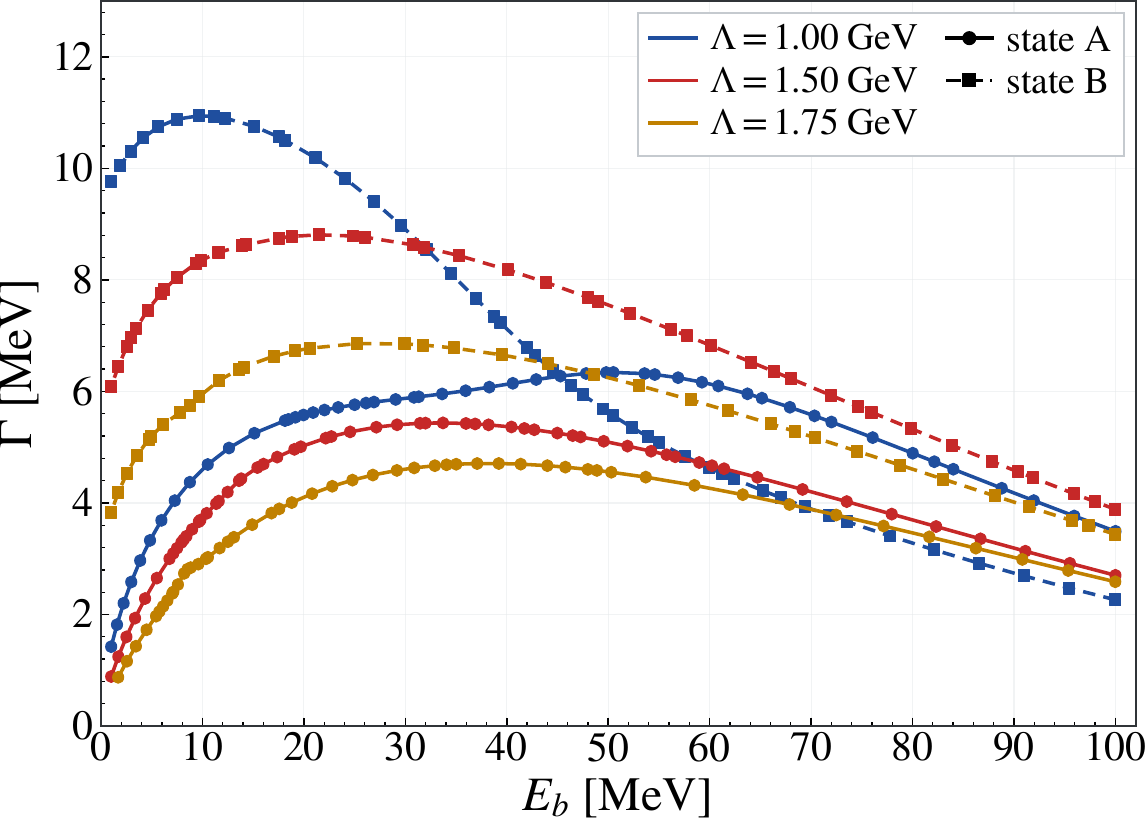}\hfill
 \includegraphics[width=0.495\linewidth]{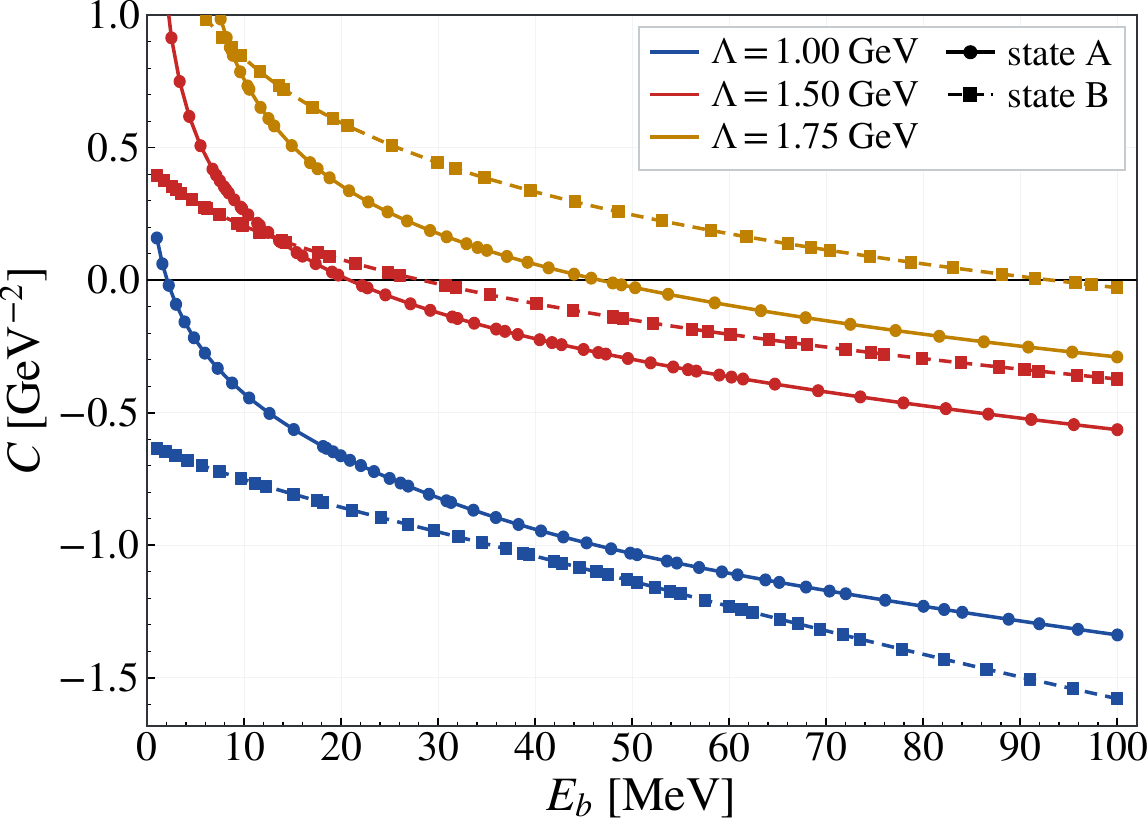}
    \caption{Left panel: width of the two three-body states as a function
    of their binding energy below the $\dsz D^*$ threshold,
    obtained by varying the contact strength $C$ at fixed cutoff. Cutoff values and states are denoted by different colors and markers~(filled circle for A, filled square for B), respectively. 
    Right panel: the contact strength required for a given binding energy.}
    \label{fig:gamma_C_vs_eb}
\end{figure}

Figure~\ref{fig:gamma_C_vs_eb} shows the widths of the two states and the strength of the three-body contact interaction as functions of the binding energy.
While the value of $C$ required to reproduce a given binding energy depends strongly on the cutoff, the corresponding width shows a much weaker cutoff dependence, in particular for state A.
This indicates that the cutoff dependence is largely absorbed by the three-body contact term.
At the same binding energy, state B is broader than state A except for $\Lambda=1.00~\gev$ and $E_b\gtrsim 45~\mev$.
From Fig.~\ref{fig:gamma_C_vs_eb}, one finds that for binding energies up to $100~\mev$, the widths of states A and B are at most about $6.3~\mev$ and $11~\mev$, respectively.
The widths obtained in Ref.~\cite{Jia:2026qah} using the fixed-center approximation for $KT_{cc}$ scattering are about $1.3~\mev$ and $0.2~\mev$ for the states at $4310~\mev$ and $4321~\mev$ (corresponding to binding energies of $E_b=17$ and 5~MeV with respect to the $\dsz D^*$ threshold),
respectively, which are significantly smaller than ours at the corresponding binding energies.

\begin{figure}[tb]
    \centering
    \includegraphics[width=0.6\linewidth]{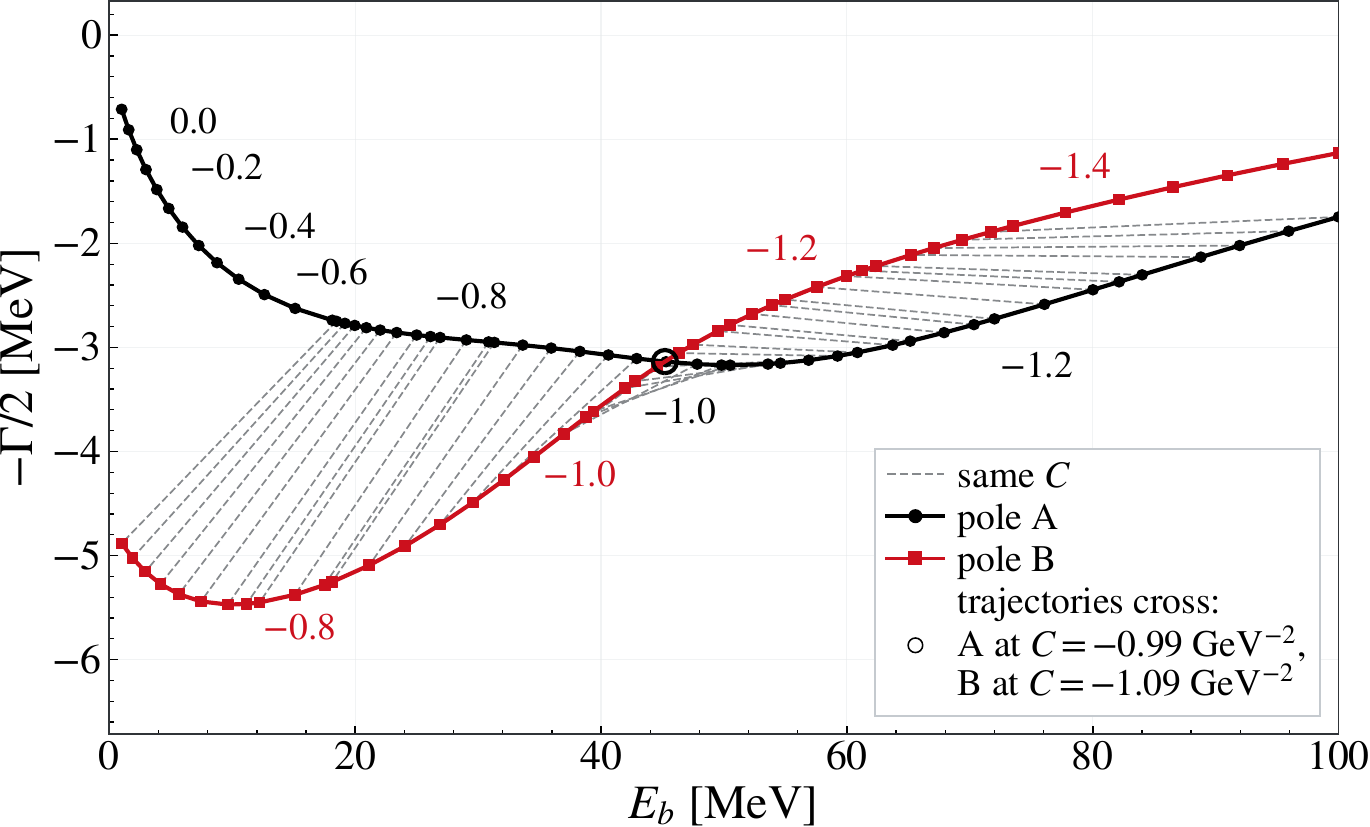}
    \caption{Trajectories of poles A and B in the complex energy plane for
    $\Lambda=1.00~\gev$ as the contact term $C$ is varied. Each pole is drawn at
    $(E_b,-\Gamma/2)$, and the numbers next to the markers give $C$ in units of $\gev^{-2}$. Gray dashed lines join the pairs of poles at the same value of $C$. The open circle marks the point where the two trajectories cross.}
    \label{fig:pole_paths}
\end{figure}

For $\Lambda=1.00~\gev$, the two curves representing the two different poles in the left panel of Fig.~\ref{fig:gamma_C_vs_eb} cross at $E_b\simeq45~\mev$ and $\Gamma\simeq6.3~\mev$.
However, the two poles pass through this point at different values of $C$, namely $-0.99~\gev^{-2}$ and
$-1.09~\gev^{-2}$ for poles A and B, respectively, as illustrated in Fig.~\ref{fig:pole_paths}.
For the larger cutoffs, the two states can have the same binding energy at the same value of $C$, but state B is then broader than state A. Thus, the two poles are indeed distinct, and their locations never coincide for the same value of $C$.

\begin{figure}[tb]
    \centering
    \includegraphics[width=0.6\linewidth]{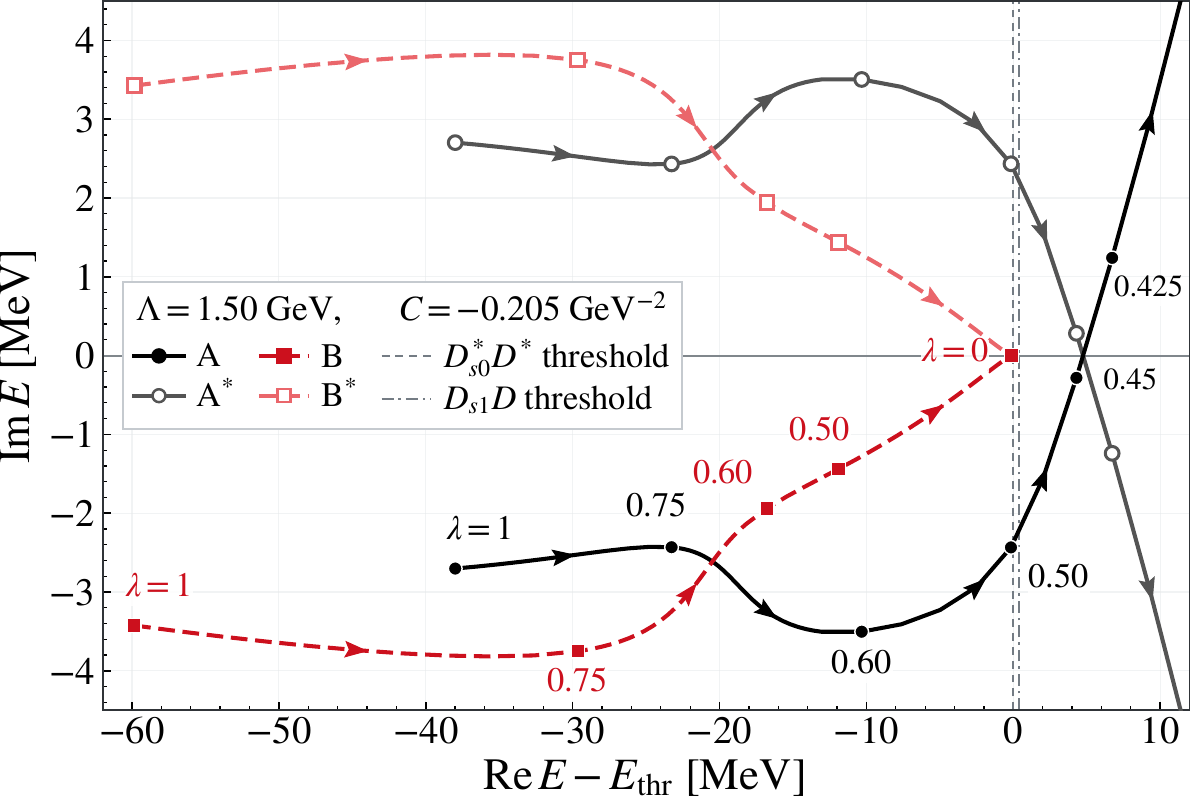}
    \caption{Trajectories of poles A and B and their complex conjugates
    as the inelastic potential is varied from its full strength to zero,
    $V^{\mathrm{inel}}\to\lambda V^{\mathrm{inel}}$.
    The arrows indicate the direction of decreasing $\lambda$,
    and the numbers next to the symbols give the values of $\lambda$.}
    \label{fig:pole_pairs}
\end{figure}
We find that for a given three-body contact term with a fixed cutoff, the locations of both poles depend sensitively on the contribution of the inelastic channels. 
To investigate that, we gradually switch off the inelastic potential by multiplying $V^\text{inel}_{ij}$ in Eq.~\eqref{eq:v_inel} with a scaling factor $\lambda$ and varying $\lambda$ from 1 to 0, while keeping $C$ and the cutoff fixed.
As shown in Fig.~\ref{fig:pole_pairs}, for $\Lambda=1.50~\gev$ and $C=-0.205~\gev^{-2}$, pole B evolves into a shallow bound state with $E_b\simeq0.12~\mev$ in the purely elastic limit,
whereas pole A moves above both the $\dsz\dst$ and $\dso D$ thresholds and crosses the real axis at $\lambda\simeq0.44$ from the $(+++)$ sheet onto the $(--+)$ sheet.\footnote{Notice that by crossing the cuts, the inelastic channels $\pi D_s D^*$ and $\pi D_s^* D$ also switches from their unphysical to physical Riemann sheets, and thus pole A and its complex conjugate A$^*$, after crossing the real $E$ axis as shown in Fig.~\ref{fig:pole_pairs}, are not on a Riemann sheet that is directly adjacent to the physical region. \label{fn:sheets} }

\subsection{Line shapes}

\begin{figure}[tb]
    \centering
    \includegraphics[width=0.49\linewidth]{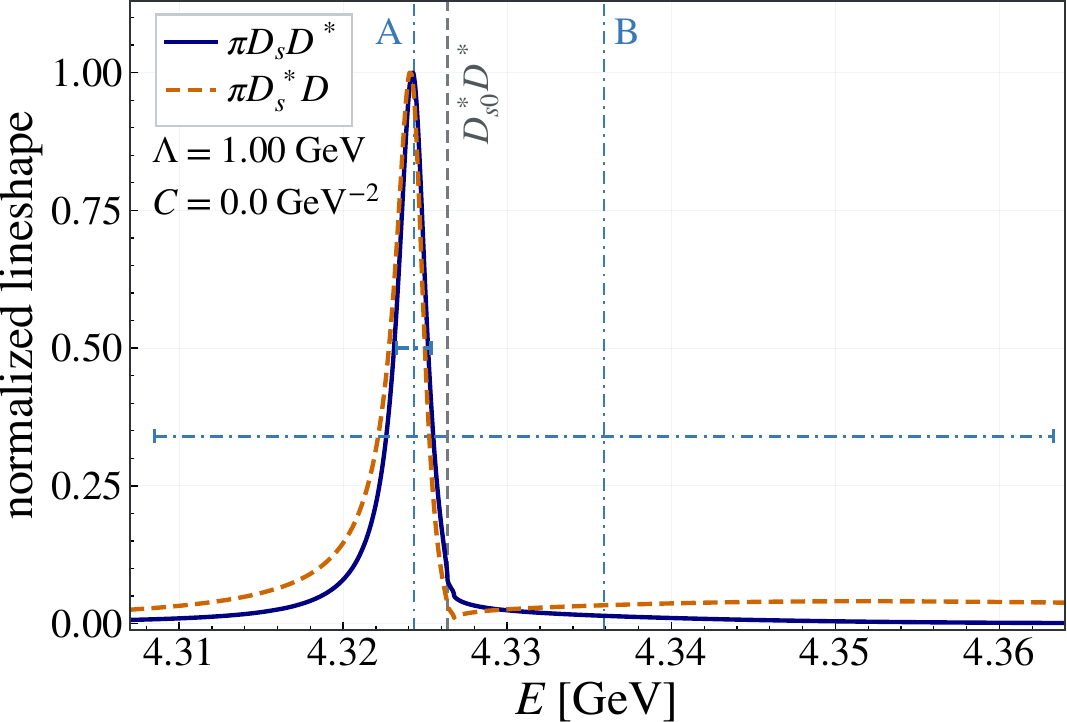}
    \includegraphics[width=0.49\linewidth]{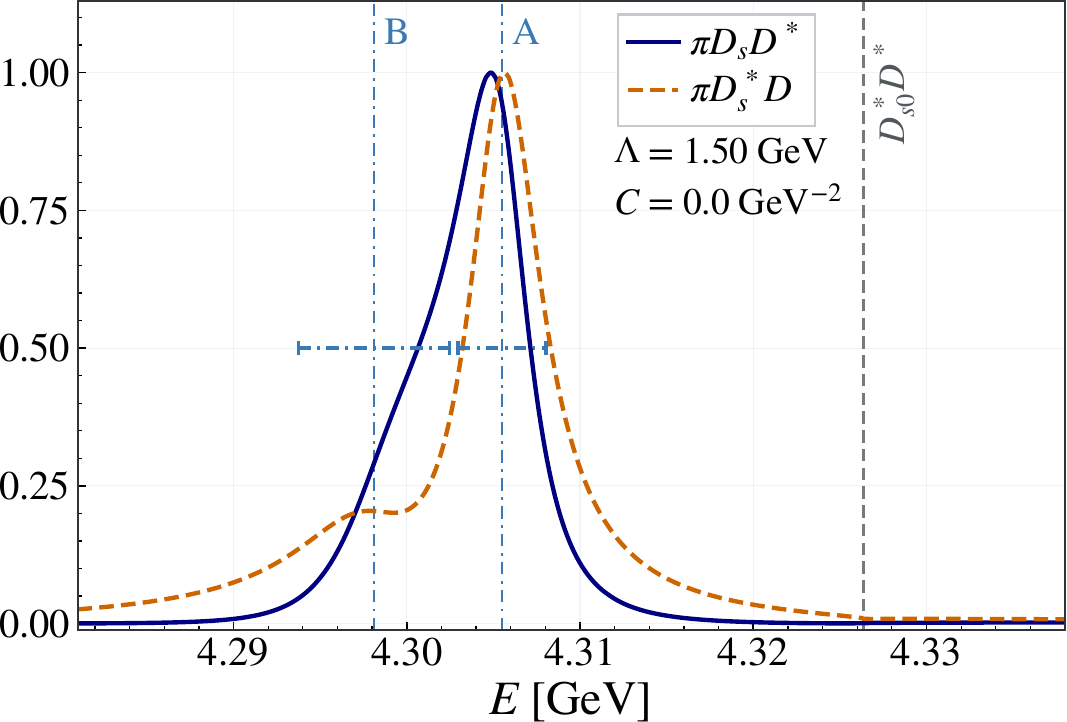}
    \caption{Line shapes for the final states $\pidsdst$ (solid blue) and
    $\pidsstd$ (dashed orange), each normalized to its maximum, as functions of the c.m. energy $E$ with the fixed-momentum subtraction.
    The left and right panels show the results with $\Lambda=1.00$ and 1.50~GeV, respectively, with the three-body contact term fixed to zero.
    The dash-dotted vertical lines (horizontal bars) mark the real parts (twice the imaginary parts) of poles A and B from the direct pole search, and the vertical dashed line marks the $\dsz D^*$ threshold.}
    \label{fig:lineshapes}
\end{figure}

In Fig.~\ref{fig:lineshapes}, we show the line shapes of Eq.~\eqref{eq:dcayrate} for the two final states, taking $\Lambda=1.00$ and 1.50~GeV with $C=0.0$~GeV$^{-2}$ as representative cases. 
In the left panel, pole B is above the $\dsz D^*$ and $\dso D$ thresholds and thus develops a large width (marked as the horizontal bar) with its value given in Table~\ref{tab:C0_poles}, while pole A is still a quasi-bound state with a small width. Consequently, pole A appears as an isolated peak on top of a much broader background. The line shapes also exhibit threshold cusps, though not as peaks (for 
discussions on  
variations of threshold cusps in coupled-channel systems, see Refs.~\cite{Dong:2020hxe, Zhang:2024qkg}). 
The right panel of Fig.~\ref{fig:lineshapes} shows results for $\Lambda=1.50$~GeV.
One sees that increasing the cutoff, while keeping the contact term fixed, increases the attraction, and thus pole A becomes more deeply bound and pole B becomes a quasi-bound state as well.
Both poles appear as peaks in the $\pidsstd$ line shape, while they form a single peak with a distorted left shoulder in the $\pidsdst$ line shape.
Especially
in the latter case, the states must be characterized by the pole positions, not by the apparent peaks.
As will be shown below, pole positions of the scattering amplitudes can also be extracted by fitting to the line shapes using a Pad\'e expansion for all these cases.

\subsubsection{Poles from Pad\'e approximants}
\label{subsec:pade_results}

Let $F(w)$ be a function that is analytic in a disc around the point $w_0$, except for a finite number of poles.
A Pad\'e approximant to $F(w)$ is given by $P^M_N(w) = Q_M(w)/R_N(w)$, with $Q$ and $R$ polynomials of order $M$ and $N$, respectively, such that $F(w) - P^M_N(w) = \mathcal{O}\big((w-w_0)^{M+N+1}\big)$ when $w\rightarrow w_0$. Thus, the zeros of $R_N$ approximate the poles of $F$.
For applications to resonance poles, see, e.g., Refs.~\cite{Masjuan:2013jha,Masjuan:2008cp,Sanz-Cillero:2010sow}. 

To account for threshold effects, we follow Ref.~\cite{Masjuan:2013jha} and perform the expansion in the conformal variable
\begin{align}
    w(s) = \frac{\sqrt{s - s_1}-\sqrt{s_2 - s}}{\sqrt{s - s_1}+\sqrt{s_2 - s}},
    \label{eq:conform_expansion}
\end{align}
where $s=E^2$, $\sqrt{s_1}$ and $\sqrt{s_2}$ are two branch points relevant to the question under study, and the square roots are chosen to be positive for $s_1<s<s_2$.
This mapping takes the $s$ plane with cuts along $(-\infty,s_1]$ and $[s_2,\infty)$ onto the interior of the unit disc in the $w$ plane. 
Since there can be two states in the same energy window, we use approximants with a quadratic denominator:
\begin{align}
    P^M_2(w)=\frac{\sum_{n=0}^{M}a_n w^n}{1+b_1 w+b_2 w^2},
  \label{eq:pade2}
\end{align}
where $a_n, b_n \in \mathbb{C}$. 

For each final state $X=\pidsstd$ or $\pidsdst$, the line shape $\sigma^X(E)$ defined in Eq.~\eqref{eq:dcayrate} can be fitted using $|P^M_2(w)|^2$. 
The pole positions are obtained from the zeros of the denominator of Eq.~\eqref{eq:pade2} in the unit disc.
Writing the denominator as $(1+c_1 w)(1+c_2 w)$, with $c_1+c_2=b_1$ and $c_1c_2=b_2$, we obtain $w_k=-1/c_k$ for each nonzero $c_k$ $(k=1,2)$. The corresponding pole positions in the $s$ plane are given by
\begin{align}
    s_k=\frac{s_1+t_k^2s_2}{1+t_k^2},
\end{align}
with $t_k=(1+w_k)/(1-w_k)$. 
Since $w$ is real in the fitted energy interval, $|1+c_k w|=|1+c_k^* w|$, so the fit fixes each $c_k$ only up to complex conjugation. Thus, we choose $\mathrm{Im}\,c_k\le0$, which puts the pole in the lower half $w$-plane.

\begin{table}[tb]
    \centering
    \caption{Comparison of the pole positions (in MeV) at $C=0$~GeV$^{-2}$ from the direct pole search with the fixed-momentum subtraction with those extracted using the Pad\'e fits to the $\pidsdst$
    line shape with the fixed-momentum (fp) and on-shell (os) subtractions.
    Fitting to the $\pidsstd$ line shape  instead leads to almost identical results.}
    \label{tab:pade_compare}
    \begin{tabular}{lc|ccc}
      \hline
      $\Lambda$ [GeV] & Pole & Direct (fp) & Pad\'e (fp) & Pad\'e (os) \\
      \hline
      $1.00$ & A & $4324.3-1.1i$ & $4324.3-1.1i$ & $4324.3-1.1i$ \\
       & B & $4335.9-27.4i$ & $4335.9-27.4i$ & $4335.8-27.3i$ \\
      \hline
      $1.50$ & A & $4305.5-2.5i$ & $4305.5-2.5i$ & $4305.4-2.6i$ \\
       & B & $4298.0-4.4i$ & $4298.0-4.4i$ & $4297.7-4.4i$ \\
      \hline
      $1.75$ & A & $4279.6-2.3i$ & $4279.6-2.3i$ & $4279.4-2.3i$ \\
       & B & $4233.0-1.9i$ & $4233.0-1.9i$ & $4232.3-1.9i$ \\
      \hline
    \end{tabular}
\end{table}

The poles extracted from fitting the line shapes using the Pad\'e approach are listed in Table~\ref{tab:pade_compare}. We find that, in the cases under study, the extracted pole positions agree well with those obtained by directly searching for poles on the Riemann sheet adjacent to the physical region in the fitted energy interval, which are also listed in the table for comparison. 
For the fits to the line shapes with $\Lambda=1.50$ and $1.75$~GeV, as well as the narrow peak with $\Lambda=1.00$~GeV, $s_1$ and $s_2$ are chosen to be the $\pidsstd$ and $\dsz\dst$ thresholds, respectively.\footnote{The $\pidsdst$ and $\dso D$ thresholds are close to these two. Since we are not interested in the region where the difference makes a sizable impact,  they are not introduced separately in the conformal variable.}
In these cases, we fit the line shapes from $0.1$ to $110~\mev$ below the $\dsz\dst$ threshold.
For $\Lambda=1.50$ and $1.75~\gev$, both poles are extracted from a single fit to each line shape, and the stability of the extracted pole positions is checked by varying the order $M$ of the numerator polynomial between 5 and 7. 
For $\Lambda=1.00~\gev$, there is only a single peak below the $\dsz\dst$ threshold in the line shapes, and we fit the same energy region by setting $b_2=0$ (thus retaining only a single pole).

\begin{figure}[tb]
  \centering
    \includegraphics[width=0.495\textwidth]{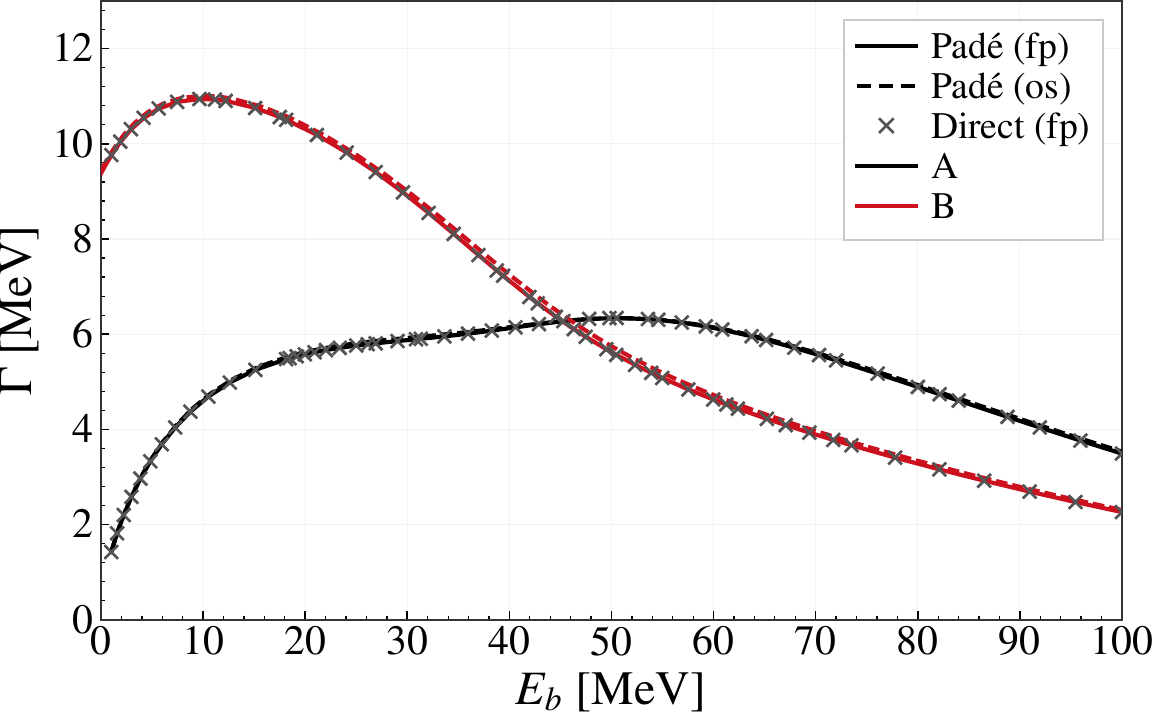}\hfill
    \includegraphics[width=0.495\textwidth]{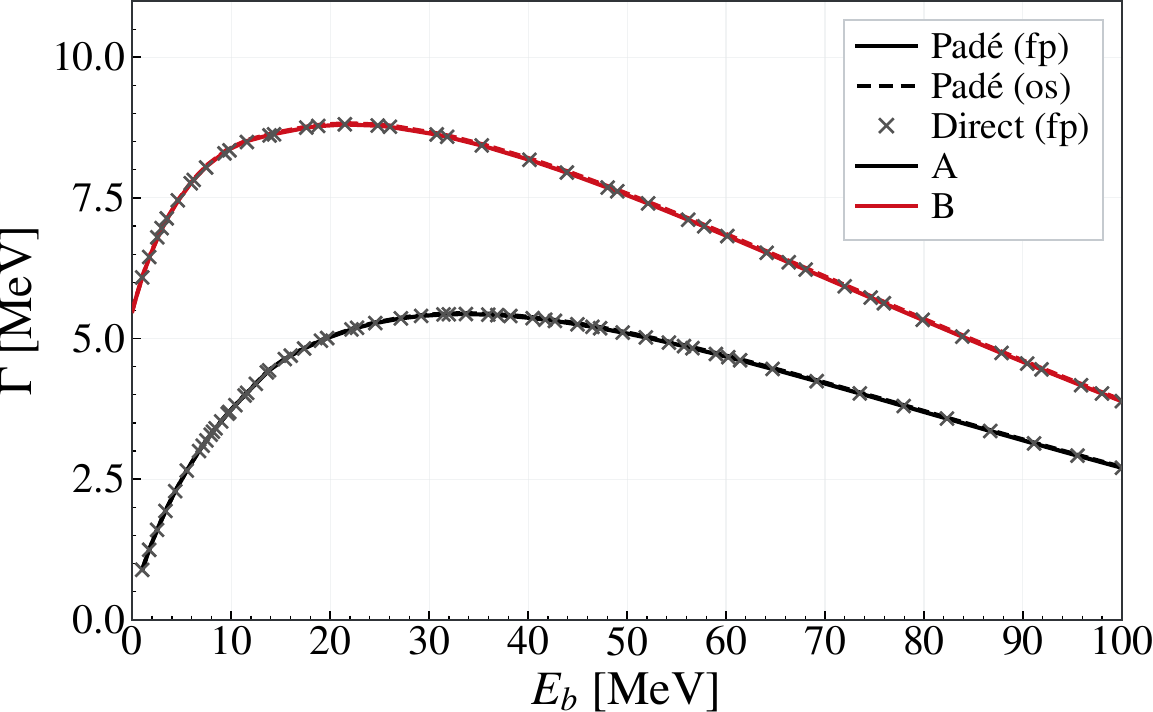}
  \caption{Width of states A and B as a function of the binding energy, extracted
  for $\Lambda=1$ (left) and $1.5~\gev$ (right), up to $100~\mev$ binding. The solid and dashed lines show the Pad\'e results in the fixed-momentum and on-shell subtraction schemes, respectively. Here the dashed lines are hardly visible as the difference from the solid lines is tiny.
  Crosses represent the results from the direct pole search with the fixed-momentum scheme. }
  \label{fig:pade_gamma_vs_eb}
\end{figure}

For $\Lambda=1.00~\gev$ pole B is located on the $(--+)$ sheet above the $\dsz \dst$ and $\dso D$ thresholds and leads only to a rather broad bump distorted due to the interference with pole A (see the line shapes in the left panel of Fig.~\ref{fig:lineshapes}). However, its location can still be extracted if we fit to the above-threshold region. 
Since this region is far from the inelastic-channel thresholds, but not far from the higher $\tcc K$ threshold, we take $\sqrt{s_1}$ and $\sqrt{s_2}$ in the conformal mapping Eq.~\eqref{eq:conform_expansion} to be the $\dso D$ and $\tcc K$ thresholds, respectively.
The line shapes are again fitted using the form of Eq.~\eqref{eq:pade2}. The fitting range is chosen to be $2~\mev\leq E-E_{\mathrm{thr}}\leq40~\mev$, such that it is above the $\dso D$ threshold while below the $\tcc K$ threshold; in this range the lower half plane of the $(--+)$ sheet is reached by directly crossing the cuts from the physical region. 
One finds that only one of the two zeros of the quadratic denominator lies inside the unit disc, corresponding to pole B, and its position agrees rather well with that obtained by direct search on the $(--+)$ sheet, as can be seen from Table~\ref{tab:pade_compare}.
Further comparison is given in Fig.~\ref{fig:pade_gamma_vs_eb}, which shows the widths extracted from the line shapes as well as those from the direct pole search as a function of the binding energy.

We checked that the dependence of the results on the subtraction scheme is weak, as can be seen by comparing the two Pad\'e results from fitting to the line shapes calculated using amplitudes in the two schemes; see Table~\ref{tab:pade_compare} and Fig.~\ref{fig:pade_gamma_vs_eb}.

\subsection{Wave function analysis}
\label{subsec:wv_fn}

The decrease of the width towards the $\dsz\dst$ threshold seen in Fig.~\ref{fig:gamma_C_vs_eb} can be understood from the overlap of the transition operator with the wave function.
The production rate of the inelastic channel $X$ can be expressed in terms of the wave function and the transition operator as 
\begin{align}
    \sigma^X\!(E)=\sum_{i j} \int \frac{\dd^3 p_\gamma}{(2 \pi)^3} \frac{\dd^3 p_\delta}{(2 \pi)^3} \Psi_i^*(E, p_\gamma) \hat{W}_{i j}^X(E, p_\gamma, p_\delta) \Psi_j(E, p_\delta) .
\end{align}
Inserting Eq.~\eqref{eq:tinelX} into Eq.~\eqref{eq:dcayrate}, we can read off the channel-$l$ component of the wave function as 
\begin{align}
    \Psi_l(E,p) = \sum_{j,k} \left[\delta_{lj}\, n_l(p)\, G_l(E,p) + \int \frac{\dd^3p_{\beta}}{(2\pi)^3}
                                    G_l(E,p)\, T^L_{lj}(E,p,p_{\beta})\, G_j(E,p_\beta)\, n_j(p_\beta)\right] \tilde{D}_{jk}(E)\, g_k,
    \label{eq:wv_fn}
\end{align}
and the transition operator for the final state $X$,
\begin{align}
    \hat{W}_{ij}^X(E,p,p') = -2\,\mathrm{Im}\left[V_{ij}^{\mathrm{inel},X}(E,p,p')\right].
    \label{eq:trns_op}
\end{align}

\begin{figure}[tb]
    \centering
    \includegraphics[width=\linewidth]{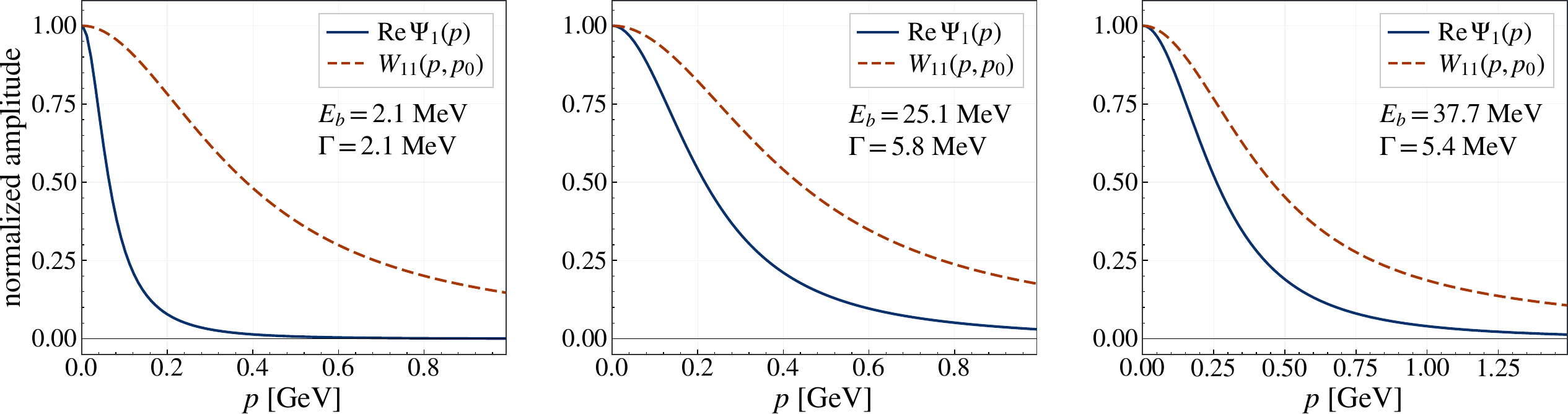}
    \caption{Real part of the $\dsz\dst$ component of the wave function and
    the transition operator $\hat W_{11}(p,p_0)$ for the $\pidsstd$ final state
    at three binding energies. The second momentum $p_0$ is held fixed in each panel.
    Each curve is normalized to its maximum.}
    \label{fig:wv_fn_op_comparison}
\end{figure}

In Fig.~\ref{fig:wv_fn_op_comparison}, the $\dsz\dst$ component of the wave function and the transition operator into the $\pidsstd$ final state are shown for a shallow (left), an intermediate (middle) and a deep (right) bound state. 
The wave function of the shallow state is narrow in momentum space (extended in position space) and overlaps little with the transition operator. The wave functions of the intermediate and the deeply bound state are increasingly extended in momentum space, and the width therefore grows with the binding energy at first. 
For deeper binding the decreasing phase space of the $\pidsdst$ and $\pidsstd$ final states takes over and the width decreases again and would vanish as the state reached the inelastic thresholds, about $210~\mev$ below the $\dsz\dst$ threshold.

\section{Summary}
\label{sec:summary}

We studied the $\ddk$ system in the isospin $I = 1/2$, strangeness $S = 1$ configuration in a relativistic three-body framework based on time-ordered perturbation theory, extending the formalism of Ref.~\cite{Zhang:2021hcl} to include inelastic channels, which are $\pidsdst$ and $\pidsstd$ for the question under study, and a three-body force. 
The dimer--spectator propagator is renormalized such that, at every spectator momentum, it has its pole at the physical dimer energy with unit residue. This allows us to employ the couplings of the dimers to the pertinent continuum channels as determined from the residues of the two-body amplitudes.

We searched for poles of the scattering amplitudes in the complex energy plane, and found that there are always two distinct poles for momentum cutoffs between 1.00 and 1.75~GeV, in the absence of a three-body contact term. 
Yet, the pole positions depend sensitively on the cutoff value: one of the two poles can even be shifted from a quasi-bound state below the $\dsz D^*$ threshold to a resonance pole above threshold on a different Riemann sheet.
This dependence is largely absorbed by a three-body contact term---a feature reported before for various stable systems, which we have investigated here
for unstable systems. Once the strength of the contact term is fixed to reproduce a given binding energy, the corresponding width shows a much weaker cutoff dependence.

Assuming equal short-distance production strengths for the three elastic channels $\dsz D^*$, $\dso D$ and $\tcc K$, we also calculate the line shapes of the inelastic channels $\pidsdst$ and $\pidsstd$. 
We show that the pole positions can also be extracted by fitting to these line shapes using the Pad\'e expansion in terms of a conformal variable that is defined accounting for nearby thresholds, even when two poles significantly overlap and lead to a single distorted peak. 
That the Pad\'e fits and the direct pole search lead to near identical results can also be seen as a validation of the Pad\'e method to extract poles from experimental line shapes, once those are available. 
To the best of our knowledge such a validation of the method has not yet been provided for systems as complicated as three-body quasi-bound or resonance states with two overlapping poles.

\vspace{0.5cm}

\section*{Acknowledgments}

We express our gratitude to Hai-Long Fu and Xu Zhang for the valuable discussions and for their contributions at the early stage of this study.
This work is supported in part by the National Key R\&D Program of China under Grant No. 2023YFA1606703; by the MKW NRW under funding code NW21-024-A; by the
Color meets Flavor cluster, funded by the Deutsche Forschungsgemeinschaft (DFG, German Research Foundation) under Germany's Excellence Strategy -- EXC 3107 -- Project-ID 533766364; by the National Natural Science Foundation of China under Grants No.~12125507, No.~12447101, and No.~12647103; and by the Chinese Academy of  (CAS) under Grant No. YSBR-101.
C.H. thanks the CAS President's International Fellowship Initiative (PIFI) under Grant No.\ 2025PD0087 for partial support.
Various AI agents were used for language polishing, cross-checking, code generation, and literature verification, under the Nullius harness framework~\cite{nullius}. The authors take full responsibility for the work.

\appendix

\section{Isospin and phase convention}
\label{apsec:iso_decomp_phase}

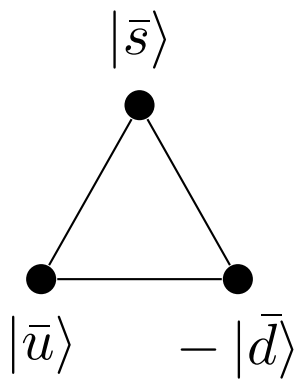
\begin{figure}[htbp]
    \centering
    \begin{tikzpicture}[%
        dot/.style={circle, fill, inner sep=2pt}
        ]
        \node[dot, label=above:{$\ket{\bar{s}}$}](sbar) {} ;
        \node[dot, below left = 1cm and 5mm of sbar, label=below:{$\ket{\bar{u}}$} ](ubar) {};
        \node[dot, below right = 1cm and 5mm of sbar, label=below:{$-\ket{\bar{d}}$}](dbar) {};

        \draw (sbar)--(ubar);
        \draw (sbar)--(dbar);
        \draw (ubar)--(dbar);
    \end{tikzpicture}
    \caption{States of the $\bar{3}$-representation in our phase convention.}
    \label{afig:phase_convention}
\end{figure}

The isospin phase convention we take is such that the anti-down quark is $-|I=1/2,I_3= 1/2\rangle$ in the isospin basis, as shown in Fig.~\ref{afig:phase_convention}, so that we have
\begin{align*}
    \ket {K^0} &= \phantom{-}\ket{1/2, -1/2}  &\ket{K^+} &= \phantom{-}\ket{1/2, +1/2}, \\
    \ket {D^0} &= \phantom{-}\ket{1/2, -1/2} & \ket{D^+} &= - \ket{1/2, +1/2}, \\
    \ket {D^{*0}} &= \phantom{-}\ket{1/2, -1/2} & \ket{D^{*+}} &= - \ket{1/2, +1/2}, \\
    \ket {D^{+}_s} &= \phantom{-}\ket{0, 0} & \ket{D^{*+}_s} &= \phantom{-}\ket{0, 0}, \\
    \ket{\pi^-} &= \phantom{-}\ket{1,-1} & \ket{\pi^0} &= \phantom{-}\ket{1,0}, \\
    \ket{\pi^+} &= -\ket{1,+1}. \\
\end{align*}
The dimers are isospin $I = 0$ states. Isospin zero combination from the two body subsystems are taken as
\begin{align}
    \ket{DK, 0,0} &= -\frac{1}{\sqrt{2}} \left[ \ket{D^+K^0} + \ket{D^0K^+} \right], \\
    \ket{D^*K, 0,0} &= -\frac{1}{\sqrt{2}} \left[ \ket{D^{*+}K^0} + \ket{D^{*0}K^+} \right], \\
    \ket{DD^*, 0,0} &= -\frac{1}{\sqrt{2}} \left[ \ket{D^+D^{*0}} - \ket{D^0D^{*+}} \right].
\end{align}
The coupling between the dimers and the isospin zero states can be described with
\begin{align*}
    \mathcal{L}_{\dsz,DK} &= -\gdszd \frac{1}{\sqrt{2}} \dsz \left[ D^{+}K^0 + D^{0}K^+ \right], \\
    \mathcal{L}_{\dso,D^*K} &= -\gdsod \frac{1}{\sqrt{2}} \dso \left[  D^{*+}K^0 + D^{*0}K^+ \right], \\
    \mathcal{L}_{\tcc,DD^*} &= -\gtddst \frac{1}{\sqrt{2}} \tcc \left[  D^+D^{*0} - D^0D^{*+} \right],
\end{align*}
where $\gdszd$, $\gdsod$ and $\gtddst$ are the couplings shown in Table~\ref{tab:thresholds_couplings}.
The dimer together with the spectator puts the $\ddk$ system in isospin $I = 1/2$.

The $D^{(*)}K\rightarrow D_s^{(*)}\pi$ transition is an isospin $I = 1$ transition. The isospin one
configurations are given by
\begin{align*}
    \ket{D^{(*)}K, 1, +1} &= -\ket{D^{(*)+}K^+},\\
    \ket{D^{(*)}K, 1, 0} &= \frac{1}{\sqrt{2}} \left[\ket{D^{(*)0}K^+} - \ket{D^{(*)+}K^0} \right],\\
    \ket{D^{(*)}K, 1, -1} &= \phantom{-}\ket{D^{(*)0}K^0},\\
    \ket{D_s^{(*)}\pi, 1, +1} &= -\ket{D_s^{(*)+}\pi^+},\\
    \ket{D_s^{(*)}\pi, 1, 0} &= \phantom{-}\ket{D_s^{(*)+}\pi^0},\\
    \ket{D_s^{(*)}\pi, 1, -1} &= \phantom{-}\ket{D_s^{(*)+}\pi^-}.\\
\end{align*}
The above phase convention and isospin decompositions lead to the factors listed in Table~\ref{tab:isospinfacs}.

\section{Renormalization of the bare dimer--spectator propagator}
\label{apsec:renorm_prop}

The unrenormalized propagator in channel $i$ is given by
\begin{align}
    G_{0i}(E, q) = \left[ E - \omega_i(q) - \sqrt{m_{0,i}^2 + q^2} - g^2_{0i} \Pi_i(E,q)  \right]^{-1},
    \label{aeq:unre_prop}
\end{align}
where $\sqrt{m_{0,i}^2 + q^2}$  is the bare free energy of the dimer, $g^2_{0i}$ the bare coupling
of the dimer to its constituents and the unrenormalized self-energy $g^2_{0i} \Pi_i(E,q)$ given in
Eq.~\eqref{eq:unre_self_en}.

Demanding that $ G_{0i}(E, q)$ has a pole at $E_{\mathrm{p}} = \omega_i(q) + \omega_{d_i}(q)$ implies
\begin{align}
    \left[ E_{\mathrm{p}} - \omega_i(q) - \sqrt{m_{0,i}^2 + q^2} - g^2_{0i} \Pi_i(E_\mathrm{p},q)  \right] = 0.
\end{align}
Using $E_\mathrm{p} = \omega_i(q)+\omega_{d_i}(q)$, we obtain
\begin{align}
    \omega_{d_i}(q) - g^2_{0i} \Pi_i(E_{\mathrm{p}},q) = \sqrt{m_{0,i}^2 + q^2}.
\end{align}
Then we may rewrite Eq.~\eqref{aeq:unre_prop} as
\begin{align}
    G_{0i}(E, q) = \left[ E - \omega_i(q) - \omega_{d_i}(q) - g^2_{0i} \left(\Pi_i(E,q) -\Pi_i(E_{\mathrm{p}},q) \right)  \right]^{-1}.
    \label{aeq:dimer_sub_prop}
\end{align}
Expanding the self-energy term $\Pi_i(E,q) - \Pi_i(E_{\mathrm{p}},q)$ around the pole $E_{\mathrm{p}}$, we get
\begin{align}
    \Pi_i(E,q) - \Pi_i(E_{\mathrm{p}},q) = \Pi_i^\prime(E_{\mathrm{p}},q) (E-E_{\mathrm{p}}) + \Pi_{R,i}(E,q),
    \label{aeq:self_en_expansion}
\end{align}
where $\Pi_i^\prime(E_{\mathrm{p}},q)$ is the derivative with respect to energy and $\Pi_{R,i}(E,q)$ contains the higher order terms.
Substituting the expansion into Eq.~\eqref{aeq:dimer_sub_prop}, we get
\begin{align}
    G_{0i}(E, q) &= \left[ E - E_{\mathrm{p}} - g^2_{0i} \Pi_i^\prime(E_{\mathrm{p}},q) (E-E_{\mathrm{p}}) - g^2_{0i} \Pi_{R,i}(E,q) \right]^{-1} \notag\\
    &= \left[ (E - E_{\mathrm{p}}) \left\{1 - g^2_{0i} \Pi_i^\prime(E_{\mathrm{p}},q) \right\}- g^2_{0i} \Pi_{R,i}(E,q) \right]^{-1}.
    \label{aeq:prop_with_Z}
\end{align}
The term in curly brackets is $Z_i^{-1}$, the inverse of the wave-function renormalization factor. With the renormalized
coupling defined by $g^2_{i} = Z_i\,g^2_{0i}$, the renormalization factor can be written in terms of either the bare coupling or the renormalized physical one:
\begin{align}
    Z_i(q) = \frac{1}{1 - g^2_{0i} \Pi_i^\prime(E_{\mathrm{p}},q)} = 1 + g^2_{i} \Pi_i^\prime(E_{\mathrm{p}},q),
\end{align}
which is Eq.~\eqref{eq:Zfactor}. Equation~\eqref{aeq:prop_with_Z} then reads
\begin{align}
    G_{0i}(E, q) = Z_i\left[ (E - E_{\mathrm{p}}) - g^2_{i} \Pi_{R,i}(E,q) \right]^{-1}.
\end{align}
The renormalized propagator, $G_i$, is related to the unrenormalized propagator, $G_{0i}$, by
 $G_i = Z^{-1}_iG_{0i}$, giving
 \begin{align}
          G_i(E, q) = \left[ (E - E_{\mathrm{p}}) - g^2_{i} \Pi_{R,i}(E,q) \right]^{-1}.
 \end{align}

From Eq.~\eqref{aeq:self_en_expansion} we have
\begin{align}
    \Pi_{R,i}(E,q)  = \Pi_i(E,q) - \Pi_i(E_{\mathrm{p}},q) - \Pi_i^\prime(E_{\mathrm{p}},q) (E-E_{\mathrm{p}}).
\end{align}
Then,
\begin{align}
    G_i(E, q) = \left[ (E - E_{\mathrm{p}}) - g^2_{i} \left( \Pi_i(E,q) - \Pi_i(E_{\mathrm{p}},q) - \Pi_i^\prime(E_{\mathrm{p}},q) (E-E_{\mathrm{p}}) \right) \right]^{-1}.
\end{align}
With $1+g_i^2\Pi_i^\prime(E_{\mathrm{p}},q) = Z_i(q)$,
\begin{align}
    G_i(E, q) = \left[ Z_i(q)\,(E - E_{\mathrm{p}}) - g^2_{i} \left( \Pi_i(E,q) - \Pi_i(E_{\mathrm{p}},q) \right) \right]^{-1}.
    \label{apeq:renorm_prop}
\end{align}

The on-shell scheme, Eq.~\eqref{eq:G_on}, follows from the same two conditions,
a pole at $E_{\mathrm{p}}$ with unit residue, with the self-energy subtracted 
along the on-shell curve, $\Pi_i(E, q_{\mathrm{on}}(E))$, which equals 
$\Pi_i(E_{\mathrm{p}}, q)$ at $E = E_{\mathrm{p}}$. Its renormalization 
factor $Z_i^{\perp}$ is derived in Eq.~\eqref{eq:Zperp}.

\subsection{Self-energy integral}
\label{apsec:self_energy}

We take $\vec q$ along the $z$ axis. With the momenta of Fig.~\ref{fig:self}, the constituent $i_1$ carries $\vec l$
and $i_2$ carries $-\vec q-\vec l$, with
\begin{gather}
    \vec q = q\begin{pmatrix}0\\0\\1\end{pmatrix}, \qquad
    \vec l = l\begin{pmatrix}\sin\theta\cos\phi\\ \sin\theta\sin\phi\\ \cos\theta\end{pmatrix}, \nonumber\\
    \omega_{i_1}(l)=\sqrt{m_{i_1}^2+l^2}, \qquad
    \omega_{i_2}(-\vec q-\vec l\,) = \sqrt{m_{i_2}^2+q^2+l^2+2\,q\,l\cos\theta} .
    \nonumber
\end{gather}
The cutoff acts on the momentum $l$ of the heavier constituent, $i_1=D$, $\dst$ and $\dst$ in channels 1, 2 and 3 respectively.
With the $+i\epsilon$ of the retarded amplitude, Eq.~\eqref{eq:unre_self_en} reads
\begin{align}
    \Pi_i(E,q) = \frac{1}{2\omega_{d_i}(q)}\int_0^\Lambda\frac{l^2\dd l}{(2\pi)^3}\int_0^{2\pi}\!\dd\phi\int_{-1}^{1}\!\dd\cos\theta\;
    \frac{1}{4\omega_{i_1}(l)\,\omega_{i_2}}\,\frac{1}{E-\omega_{i_1}(l)-\omega_{i_2}-\omega_i(q)+i\epsilon} .
    \label{aeq:self_en_start}
\end{align}
The $\phi$ integral gives $2\pi$. We change the integration variable from $\cos\theta$ to $\omega_{i_2}$,
\begin{align}
    \omega_{i_2}\,\dd\omega_{i_2} = q\,l\,\dd\cos\theta, \qquad
    \omega^{\pm}_{i_2}(q,l) \equiv \omega_{i_2}\big|_{\cos\theta=\pm1} = \sqrt{m_{i_2}^2+(q\pm l)^2} ,
    \label{aeq:omega_pm}
\end{align}
and with $x_0(l)=E-\omega_{i_1}(l)-\omega_i(q)$ obtain
\begin{align}
    \Pi_i(E,q) = -\frac{1}{2\omega_{d_i}(q)\,q}\int_0^\Lambda\frac{l\,\dd l}{(2\pi)^2}\,\frac{1}{4\omega_{i_1}(l)}
    \int_{\omega_{i_2}^-}^{\omega_{i_2}^+}\frac{\dd\omega_{i_2}}{\omega_{i_2}-x_0(l)-i\epsilon} .
    \label{aeq:self_omega}
\end{align}
Using the Sokhotski-Plemelj formula,
we can work out the $\omega_{i_2}$ integral as
\begin{align}
    \Pi_i(E,q) = -\frac{1}{2\omega_{d_i}(q)\,q}\int_0^\Lambda\frac{l\,\dd l}{(2\pi)^2}\,\frac{1}{4\omega_{i_1}(l)}
    \left\{\ln\left|\frac{\omega_{i_2}^+-x_0(l)}{\omega_{i_2}^--x_0(l)}\right|
    + i\pi\,\Theta\big(\omega_{i_2}^+-x_0\big)\,\Theta\big(x_0-\omega_{i_2}^-\big)\right\}.
    \label{apeq:self_lint}
\end{align}
The denominator of Eq.~\eqref{aeq:self_en_start} vanishes only for
$E-\omega_i(q)\ge\sqrt{(m_{i_1}+m_{i_2})^2+q^2}$, i.e.\ only above the $\ddk$ threshold $m_i+m_{i_1}+m_{i_2}$, which lies
about $45~\mev$ above $E_{\mathrm{thr}}$, the binding energy of the $\dsz$ in $DK$.
For the real
energies considered the $i\pi$ term therefore vanishes and $\Pi_i$ is real. For 
complex $E$
the curly bracket becomes $\ln\big[(\omega_{i_2}^+-x_0)/(\omega_{i_2}^--x_0)\big]$ 
on its principal branch, since the
phase of $\omega_{i_2}-x_0$ changes by less than $\pi$ between the limits.

\subsection{Self-energy at the on-shell momentum}
\label{apsubsec:onshelint}

The on-shell scheme, Eq.~\eqref{eq:G_on}, subtracts the self-energy at the on-shell momentum $q_{\mathrm{on}}(E)$ of
Eq.~\eqref{eq:qcm}. Inserting it into Eq.~\eqref{apeq:self_lint} gives
\begin{align}
    \Pi_i(E,q_{\mathrm{on}}) = -\frac{1}{2\omega_{d_i}(q_{\mathrm{on}})\,q_{\mathrm{on}}}\int_0^\Lambda\frac{l\,\dd l}{(2\pi)^2}\,
    \frac{1}{4\omega_{i_1}(l)}\Big\{\ln\big[\mathrm{div}_1(l)\big]-\ln\big[\mathrm{div}_2(l)\big]\Big\}, 
    \label{aeq:self_on}
\end{align}
where 
\begin{align}
   \mathrm{div}_{1,2}(l) = \omega_{i_2}^\pm(q_{\mathrm{on}},l)
   + \omega_{i_1}(l) + \omega_i(q_{\mathrm{on}}) - E.
\end{align}
The logarithms have complex arguments, and their branch points are the zeros of $\mathrm{div}_1$ and $\mathrm{div}_2$
in the complex $l$ plane. 
On the on-shell curve, $E=\omega_i(q_{\mathrm{on}})+\omega_{d_i}(q_{\mathrm{on}})$, a zero of
$\mathrm{div}_{1,2}$ means
\begin{align}
    \omega_{d_i}(q_{\mathrm{on}}) = \omega^\pm_{i_2}(q_{\mathrm{on}},l)+\omega_{i_1}(l) .
    \nonumber
\end{align}
At $l=0$, where $\omega^\pm_{i_2}(q_{\mathrm{on}},0)=\sqrt{m_{i_2}^2+q_{\mathrm{on}}^2}$ and $\omega_{i_1}(0)=m_{i_1}$, both
functions vanish at the energy $E_0$ that solves
\begin{align}
    \omega_{d_i}\big(q_{\mathrm{on}}(E_0)\big) = m_{i_1} + \sqrt{m_{i_2}^2 + q_{\mathrm{on}}^2(E_0)} .
    \label{aeq:E0}
\end{align}
$E_0$ lies $24.6$ and $24.0~\mev$ below $E_{\mathrm{thr}}$ in channels 1 and 2, respectively, and above $E_{\mathrm{thr}}$ in
channel 3.

\begin{figure}[tb]
\centering
\includegraphics[width=0.49\textwidth]{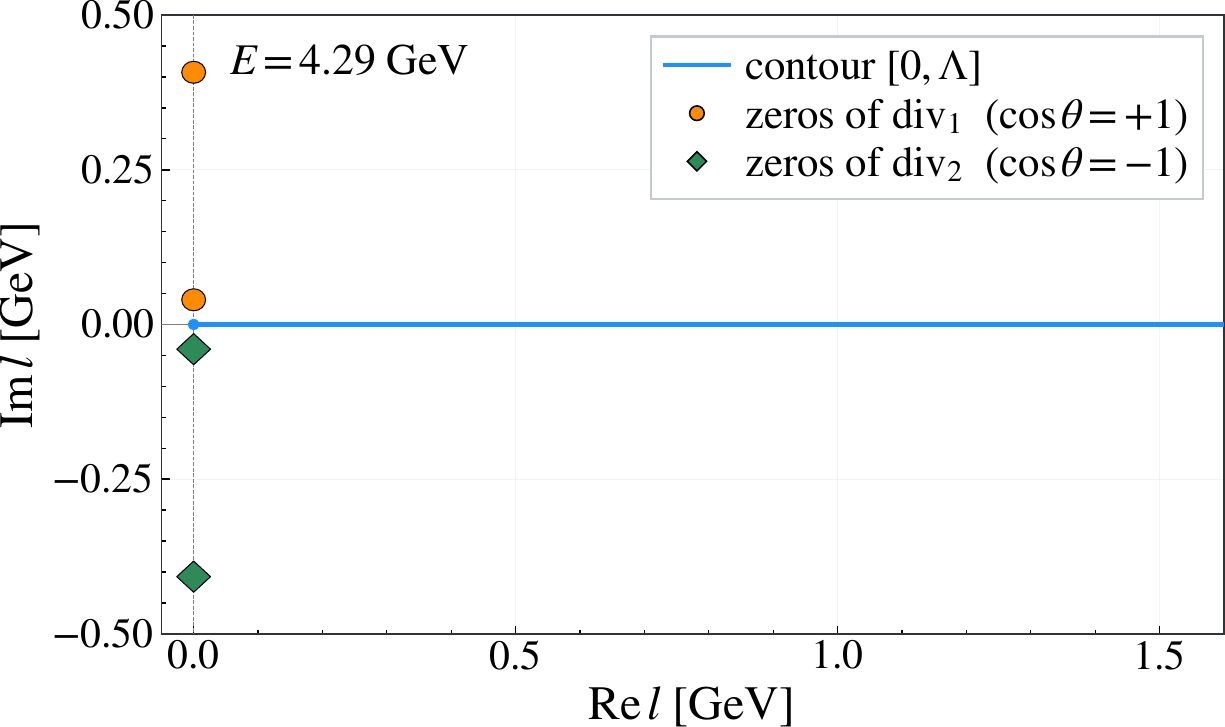}\hfill
\includegraphics[width=0.49\textwidth]{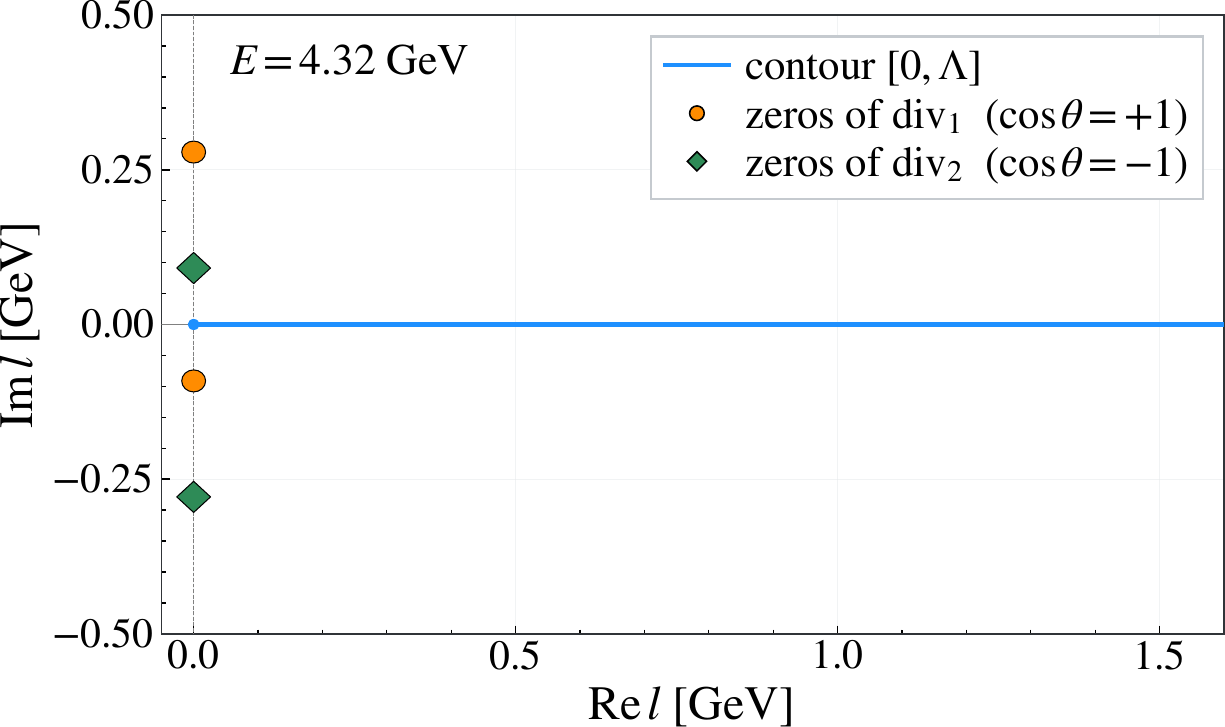}
\caption{Zeros of $\mathrm{div}_1$ (circles) and $\mathrm{div}_2$ (diamonds) in the complex $l$ plane for the $\dsz\dst$ channel at $E<E_0$ (left panel)
and $E>E_0$ (right panel).}
\label{afig:zeros}
\end{figure}

Figure~\ref{afig:zeros} shows the positions of the zeros of $\mathrm{div}_1$ and $\mathrm{div}_2$ in the $\dsz\dst$
channel at one energy below and one above $E_0$. The zeros approach $l=0$ from opposite sides of the contour
$[0,\Lambda]$ and exchange sides at $E_0$. 
Between the threshold and $E_0$, the contour $[0,\Lambda]$ gives the analytic
continuation of $\Pi_i(E,q_{\mathrm{on}}(E))$ in $E$. At $E_0$ a zero passes through the endpoint $l=0$, and below
$E_0$ the contour $[0,\Lambda]$ would give the integral on the wrong sheet. To keep, below $E_0$, the arrangement of
contour and zeros that holds above it, we deform the contour.

\begin{figure}[tb]
\centering
\includegraphics[width=0.5\textwidth]{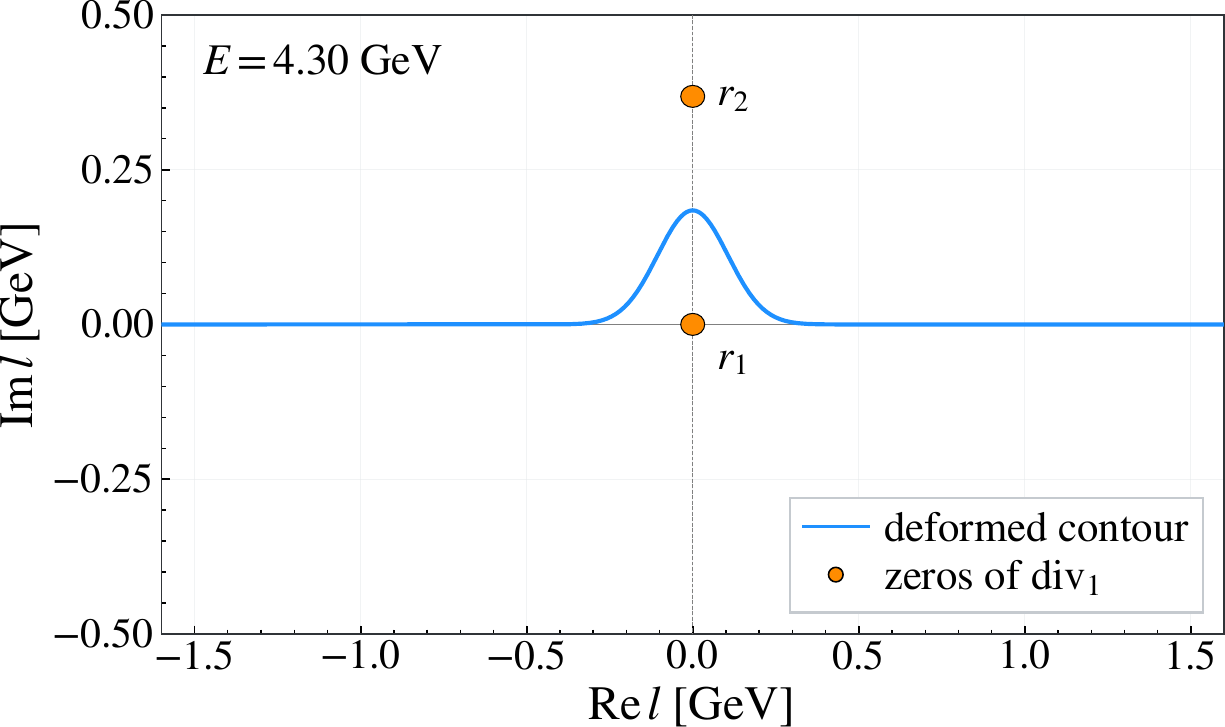}
\caption{Deformed integration contour in the complex $l$ plane
for the $\dsz\dst$ channel at $E<E_0$.}
\label{afig:deformed}
\end{figure}

Since $\omega^-_{i_2}(q_{\mathrm{on}},l)=\omega^+_{i_2}(q_{\mathrm{on}},-l)$ and $\omega_{i_1}(l)$ is even in $l$,
$\mathrm{div}_2(l)=\mathrm{div}_1(-l)$. Together with the prefactor $l/\big(4\omega_{i_1}(l)\big)$, which is odd in $l$,
we can fold the integral onto the symmetric interval,
\begin{align}
    \int_0^\Lambda\dd l\,\frac{l}{4\omega_{i_1}(l)}\Big\{\ln\big[\mathrm{div}_1(l)\big]-\ln\big[\mathrm{div}_2(l)\big]\Big\}
    =\int_{-\Lambda}^{\Lambda}\dd l\,\frac{l}{4\omega_{i_1}(l)}\,\ln\big[\mathrm{div}_1(l)\big].
    \label{aeq:fold}
\end{align}
After folding only the zeros of $\mathrm{div}_1$ remain, and $l=0$ is an interior point of the contour, which can
therefore be lifted away from the zeros. We use a Gaussian bump to deform the contour as illustrated in Fig.~\ref{afig:deformed}:
\begin{align}
    l(t)=t+i\,h\,e^{-(t/\sigma)^2},\qquad
    \frac{\dd l}{\dd t}=1-\frac{2iht}{\sigma^2}\,e^{-(t/\sigma)^2},\qquad t\in[-\Lambda,\Lambda],\qquad \sigma=0.15~\gev .
    \label{aeq:bump}
\end{align}
For real $E$ the zeros $r_1$ and $r_2$ of $\mathrm{div}_1$ next to $l=0$, with $|r_1|<|r_2|$, lie on the imaginary $l$
axis. Below $E_0$ both lie above the real axis, while above $E_0$, $r_1$ lies below it; see the left and right panels of Fig.~\ref{afig:zeros}, respectively. A bump of
height $|r_1|<h<|r_2|$ passes above $r_1$ and below $r_2$ and thus restores the arrangement above $E_0$. We take $h=(|r_1|+|r_2|)/2$ where $r_1$ lies above the contour, $\im r_1>0$, and $h=0$ where
it lies below, for real and complex $E$. The logarithm starts on its principal branch at $t\simeq-\Lambda$ and is continued along the contour.

\section{Inelastic loops}
\label{apsec:inelint}

The intermediate state $i_1x_1x_2$ of $V^{\mathrm{inel}}_{ij}$, Eq.~\eqref{eq:v_inel}, i.e.\ $\pidsdst$ or $\pidsstd$, has its threshold about $210~\mev$ below the $\dsz \dst$ threshold and goes on shell inside the integration region. 
In this appendix, we discuss the evaluation of the corresponding inelastic loops.
We rotate the integration paths of both loop momenta into the complex plane, which allows for a straightforward analytic continuation in $E$ onto the adjacent unphysical Riemann sheet to search for resonance poles of the amplitude.

We start from the frame in which $\vec p$ points along the $z$ axis and $\vec p\,'$ lies in the $xz$ plane, and rotate
it such that $\vec q$ points along the $z$ axis:
\begin{align}
    \vec{q} = q\begin{pmatrix} \sin \alpha \cos \beta \\ \sin\alpha \sin \beta \\ \cos \alpha \end{pmatrix}
    &\to q\begin{pmatrix} 0 \\ 0 \\ 1 \end{pmatrix}, \qquad
    \vec{p} = p\begin{pmatrix} 0 \\ 0 \\ 1 \end{pmatrix} \to p\begin{pmatrix} - \sin \alpha \\ 0 \\ \cos \alpha \end{pmatrix}, \nonumber\\
    \vec{p}\,' = p'\begin{pmatrix} \sin \theta \\ 0 \\ \cos \theta \end{pmatrix}
    &\to p'\begin{pmatrix} \cos \alpha\, \cos \beta\, \sin \theta- \sin \alpha\, \cos \theta \\ -\sin \beta\, \sin \theta \\
    \sin \alpha\, \cos \beta \,\sin \theta + \cos \alpha\, \cos \theta \end{pmatrix} .
    \label{aeq:box_frame}
\end{align}
In these coordinates we define the inner loop momentum $\vec l$ and write the loop integral measures as
\begin{align}
    \vec{l} = l\begin{pmatrix} \sin \gamma \,\cos\delta \\ \sin \gamma \,\sin \delta \\ \cos\gamma \end{pmatrix}, \qquad
    \dd^3q = q^2\dd q\,\dd\cos\alpha\,\dd\beta, \qquad \dd^3l = l^2\dd l\,\dd\cos\gamma\,\dd\delta,
    \label{aeq:lvec}
\end{align}
with $\alpha,\gamma,\theta\in[0,\pi]$ and $\beta,\delta\in[0,2\pi]$. With the labels of Fig.~\ref{fig:inel-ch1}, the
energies that depend on the loop momenta are $\omega_{i_1}(q)$, $\omega_{x_1}(l)$ and
\begin{align}
    \omega_{x_2}^2 &= m_{x_2}^2 + q^2 + l^2 + 2ql\cos\gamma, \notag\\ 
    \omega_{i_2}^2 &= m_{i_2}^2 + p^2 + q^2 + 2pq\cos\alpha, \nonumber\\
    \omega_{j_2}^2 &= m_{j_2}^2 + p'^2 + q^2 + 2p'q\,(\sin\theta\sin\alpha\cos\beta + \cos\theta\cos\alpha) .
    \nonumber
\end{align}
Grouping the factors of Eqs.~\eqref{eq:v_inel} and~\eqref{eq:inner_loop_int} into the incoming side, the outgoing side and the inner loop, we obtain
\begin{align}
    V^{\mathrm{inel}}_{ij}(E,p,p',\cos\theta) &= g_ig_jN_{ij}\,\mathrm{iso}_{ij,\mathrm{inel}}
    \int\frac{\dd^3q}{(2\pi)^3}\, L_i\, R_j \int\frac{\dd^3l}{(2\pi)^3}\,
    \frac{g_c\,g_d}{4\,\omega_{x_1}\omega_{x_2}\,D}, 
\end{align}
with
\begin{align}
    L_i &= \frac{1}{4\,\omega_{i_1}\omega_{i_2}}\,\frac{1}{E-\omega_{i_1}-\omega_{i_2}-\omega_i(p)}, \notag\\ 
    R_j &= \frac{1}{2\,\omega_{j_2}}\,\frac{1}{E-\omega_{i_1}-\omega_{j_2}-\omega_j(p')}, \nonumber\\
    D &= E-\omega_{i_1}(q)-\omega_{x_1}(l)-\omega_{x_2} ,
    \label{aeq:box_LR}
\end{align}
where $L_i$ depends on $(p,q,\alpha)$, $R_j$ on $(p',q,\alpha,\beta,\theta)$, and $D$ only on $(q,l,\gamma)$.
The external momenta enter the inner loop only through the $g_c$ and $g_d$ vertices.
The denominators of $L_i$ and $R_j$ vanish only above the $\ddk$ threshold, like that of the self-energy
(see App.~\ref{apsec:self_energy}), and $D$ vanishes where $i_1x_1x_2$ goes on shell.

\begin{figure}[tb]
    \centering
    \includegraphics[width=\textwidth]{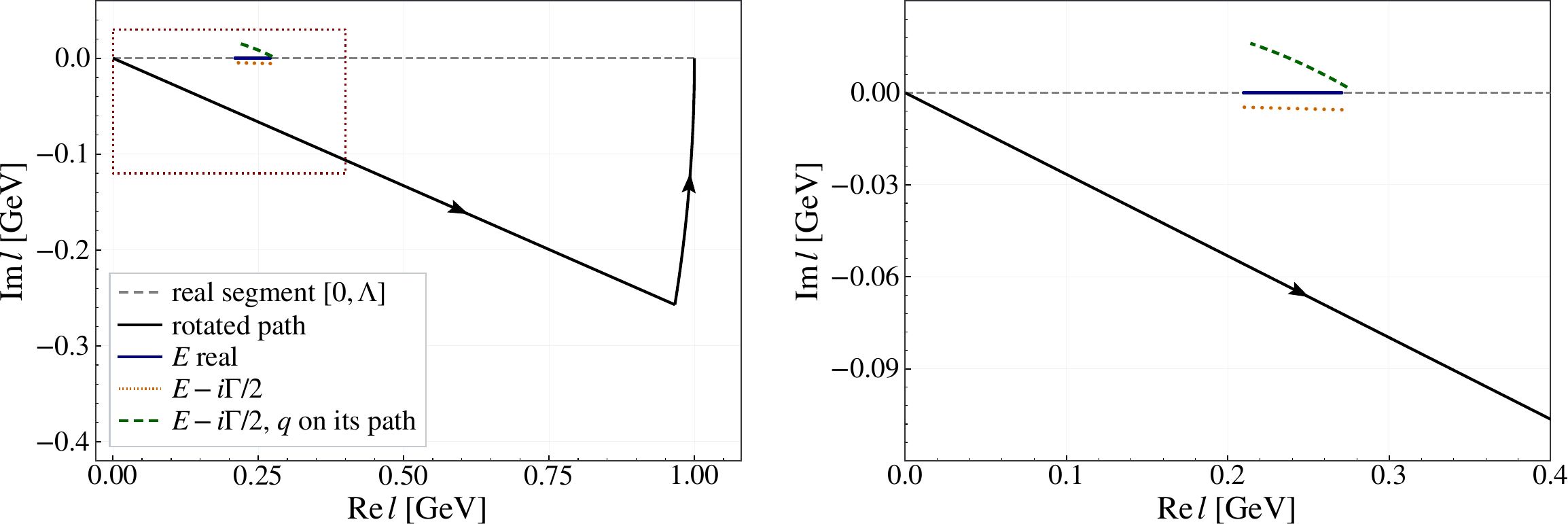}
    \caption{Rotated integration path in the complex $l$ plane, as given in Eq.~\eqref{aeq:rot_path}. 
    For illustration, zeros of $D$ for
    $V^{\mathrm{inel}}_{22}$ ($\dst\pi D_s$) are plotted with the following parameters: $\Lambda=1.00~\gev$, $E=\mathrm{thr}_0-30~\mev$, $q=0.25~\gev$, and
    $\cos\gamma\in[-1,1]$, where the blue solid line shows the zeros of $D$ for real $E$ and $q$ and the orange dotted and green dashed lines show the zeros of $D$
    for $E\to E-i\Gamma/2$ with $\Gamma=10~\mev$ with real and rotated $q$, respectively.
    The gray dashed line denotes $[0,\Lambda]$. The right panel shows an enlarged view of the region inside the dotted box in the left panel.}
    \label{afig:box_paths}
\end{figure}

For both loop momenta, $k=q$ and $k=l$, the segment $[0,\Lambda]$ is replaced by a ray of length $\Lambda$ and an arc joining the end of the ray to the real axis, as illustrated in Fig.~\ref{afig:box_paths}. To be specific, it is given by 
\begin{align}
    k(t) = t\,e^{-i\psi}, \quad t\in[0,\Lambda],
\end{align} 
followed by
\begin{align}
    k(\varphi) = \Lambda\,e^{-i(\psi-\varphi)}, \quad \varphi\in[0,\psi].
    \label{aeq:rot_path}
\end{align}
On the ray, every energy $\omega=\sqrt{m^2+k^2}$ has
$\im\omega<0$, so $\im D>0$ for real $E$. $D$ thus cannot vanish on the path, and by Cauchy's theorem the rotated
integral equals the real-axis integral with $E\to E+i\epsilon$.

At a complex energy $E=M-i\Gamma/2$, the zeros of $D$ leave the real axis, which are also shown in Fig.~\ref{afig:box_paths} in
the complex $l$ plane at fixed $q$.
For the kinematics shown, the zeros lie between the real axis and the rotated $l$ integration path for real $q$ (see the orange dotted line in the plot).
As $q$ is rotated into the lower half of the complex $q$-plane, the zeros move upwards across the real $l$-axis (see the green dashed line). 
Thus, during the simultaneous rotation of both the $q$ and $l$ integration paths, the zeros cross the $l$ integration path.
Consequently, at such a complex energy, the integrals along the rotated paths and those along the real axes are no longer equal.
They differ by the contribution from the analytic continuation of the discontinuity of the loop across the cuts of the inelastic channels $\pi D_s D^*$ and $\pi D_s^* D$. 

For real $E$ above the inelastic thresholds, integrating over both loop momenta $q$ and $l$ along the rotated paths leads to the same result as integrating them along the real axes evaluated at $E+i\epsilon$ on the physical sheet of the complex $E$-plane. 
Since the rotated integral remains analytic in $E$ as long as no singularity of the integrand reaches the integration contours, it provides the analytic continuation of the amplitude from the upper rim of the inelastic cuts into the lower half-plane of the adjacent unphysical Riemann sheet.
In contrast, for $\im E<0$, integrating both $q$ and $l$ directly along the real axis yields the inelastic potential on the physical sheet.

In our calculation, we choose $\psi=0.26$ for the search of poles. With this choice of $\psi$, the zeros stay above the integration path of the loop momentum $l$ for $q$ along its integration path. 
Along the rotated paths, the real parts of the denominators of $L_i$ and $R_j$ remain negative, and the arguments of all square roots have positive real parts, so the square roots stay on their principal branches.

\printbibliography

\end{document}